\documentclass[aps,prd,preprint,onecolumn,superscriptaddress,nofootinbib]{revtex4-2}

\usepackage{amsfonts, amsmath, amssymb, graphicx, color}
\usepackage[export]{adjustbox}
\usepackage{hyperref}
\usepackage{cleveref}
\crefname{appendix}{appendix}{appendices}
\Crefname{appendix}{Appendix}{Appendices}
\usepackage{outlines}
\usepackage{sidecap}
\usepackage[pass]{geometry}
\usepackage[normalem]{ulem}

\usepackage{tikz}
\usepackage[subpreambles=true]{standalone}
\usepackage{multirow}
\usepackage{setspace}
\usepackage{pgfplotstable}
\usepackage{booktabs}

\definecolor{teal}{rgb}{0,.35,.35}
\definecolor{nicegreen}{rgb}{.1,.5,.1}
\definecolor{darkblue}{rgb}{0,0,.5}
\newcommand{\iterativesubtraction}{IBSS}

\newcommand{\Abg}{A_\text{cos}}
\newcommand{\Afg}{A_\text{ast}}
\newcommand{\OmGW}{\Omega_\text{GW}}
\newcommand{\dist}{\mathcal{D}}

\newcommand{\SNRthr}{7}
\newcommand{\years}{4}

\hypersetup{colorlinks,
    citecolor=blue,
    linkcolor=blue,
    urlcolor=black}

\begin{document}

\title{Biases in the Separation of the Stochastic Gravitational-Wave Components at LISA:\\
Source Resolvability Makes the Templates Interdependent
}

\author{Marco Finetti}
\email{mfinetti@ua.pt}
\affiliation{
    Departamento de Física, Universidade de Aveiro, Campus de Santiago, 3810-183 Aveiro, Portugal
    }
\affiliation{Department of Mathematics and Physics, University of Stavanger, NO-4036 Stavanger, Norway}

\author{Nikolaos Karnesis}
\affiliation{Research Center for Astronomy and Applied Mathematics, Academy of Athens,
Soranou Efessiou 4, 11527 Athens, Greece}
\affiliation{School of Physics, Aristotle University Thessaloniki, 54006 Thessaloniki, Greece}

\author{Germano Nardini}
\affiliation{Department of Mathematics and Physics, University of Stavanger, NO-4036 Stavanger, Norway}

\date{\today}
\begin{abstract}
We identify a source of bias in the separation of the stochastic gravitational-wave components at LISA.
Current approaches separate the stochastic gravitational-wave components using flexible, parametric templates that accurately model the overall signal caused by the unresolved binaries of \emph{each} astrophysical population. However, each template is derived for one source class at a time (e.g., Galactic binaries or extreme mass-ratio inspirals), with the instrumental noise as the only other contribution to the stochastic floor, without accounting for the changes induced by the other stochastic components.
We show that the coexistence of multiple stochastic components alters the templates.
While one could in principle construct improved templates that account for the coexistence of several astrophysical populations, this becomes computationally prohibitive if an unknown cosmological component is present.
We quantify the resulting bias for several cosmological-signal benchmarks. For signals peaked near the knee of the Galactic stochastic signal, 
the bias in the reconstructed cosmological parameters can exceed ten times their statistical uncertainties, jeopardizing the conclusions of current forecasts. For flat signals, the cosmological amplitude is recovered, but the bias is transferred to the parameters of the Galactic template. Our findings suggest that achieving an unbiased separation of the stochastic components may require incorporating information inferred from the resolved sources identified by the global fit.
\end{abstract}
\maketitle
\newpage

\tableofcontents

\section{Introduction}\label{sec:introduction}

The Laser Interferometer Space Antenna (LISA) will observe gravitational waves (GWs) in the millihertz band, a frequency range populated by a rich mixture of sources at vastly different distances, and hence epochs. The mission's targets include astrophysical systems, such as Galactic binaries (GB) and extragalactic binaries composed of white dwarfs, neutron stars, and black holes, as well as early-Universe phenomena such as inflation, phase transitions, and cosmic strings. Detecting these sources promises breakthroughs ranging from precision tests of general relativity to tracing the cosmic growth of massive black holes and measuring the expansion history of the Universe and its particle physics content. Realizing this potential, however, hinges on overcoming a major data-analysis challenge: in the LISA data stream, the overlap of signals in both time and frequency makes it impossible to resolve every source individually, while errors in some source reconstructions may bias the inferred properties of others.

More specifically, millions of Galactic compact binaries, predominantly pairs of white dwarfs, emit continuously in the LISA band~\cite{LISA:2024hlh, Korol:2017qcx, Korol:2020lpq, Schult:2026mei, Toubiana:2024qxc, Nelemans:2013yg, Nelemans:2003xp}. While a small fraction ($\sim 1\%$) of them is expected to be individually resolvable over multi-year observations, the unresolved remainder adds up to a stochastic GW signal coming from the Galactic disk. Inspiralling extragalactic binaries composed of stellar-mass black holes, neutron stars, and white dwarfs are also abundant. Most are too distant to be individually resolved, collectively producing a stochastic GW signal distributed across the sky. Massive black hole binaries and extreme mass-ratio inspirals (EMRIs) are also expected to yield both individually resolvable events and subthreshold ones; depending on the population model, the latter may be numerous and loud enough to produce a stochastic contribution detectable by LISA. Finally, several early-Universe processes may generate stochastic GW signals that are expected to be approximately isotropic and could fall within LISA's sensitivity band. Therefore, the LISA data stream will contain a very large number of individually resolvable astrophysical sources standing out above a stochastic floor made up of instrumental noise together with astrophysical and, possibly, cosmological components.\footnote{Throughout this work, \emph{noise} denotes only the instrumental noise, and the \emph{stochastic floor} indicates everything that is not a resolvable source, instrumental noise included: its contributions are the \emph{stochastic components}. We call the stochastic signals of astrophysical and cosmological origin the astrophysical and cosmological stochastic signals, avoiding the terms foreground and background, which suggest a hierarchy between them.}

The separation of individually resolvable sources from the underlying stochastic floor is expected to be performed through the so-called global fit~\cite{Littenberg:2020bxy,Littenberg:2023xpl,Strub:2023zxl,Strub:2024kbe,Katz:2024oqg,Deng:2025wgk}. Whether the global fit will also separate the stochastic floor into its astrophysical, cosmological, and instrumental components, or whether this separation can instead be performed in post-processing, is still under evaluation. The variety of plausible cosmological signals and potential unknown systematics in the in-flight instrumental noise make it difficult to characterize the data with a small number of reliable templates. Conversely, restricting the global fit to modeling the overall stochastic signal with agnostic templates may fail to account for leakage between the stochastic components and the resolvable sources, and such leakage may be difficult to correct in post-processing, potentially leading to biased reconstructions or misidentification of weak transient and persistent signals.

So far, global fit pipelines have been developed and tested only on idealized data sets with simplified noise and source populations. In particular, these studies assume stationary noise, identical noise properties across the three spacecraft, and analytic orbits. Most relevant to this work, none of them has yet analyzed data containing a cosmological signal: so far, stochastic signals have only been searched for in the residuals of global fits run in their absence~\cite{Rosati:2024lcs}. Current forecasts of LISA's ability to detect and reconstruct a cosmological stochastic signal therefore rely on simplifying assumptions that avoid the computational cost of a global fit. A common approach is to assume that data segments affected by glitches and other noise irregularities can be identified and removed, and that resolvable sources can be reconstructed precisely enough to be completely subtracted from the data. The remaining data then contain only stochastic contributions, which can be simulated as the sum of astrophysical, cosmological, and instrumental-noise components. Such simulated data are then used to quantify LISA's ability to detect and characterize the stochastic signal and its individual components, with the components separated by means of state-of-the-art parametric templates for the astrophysical stochastic signals, each derived from a single population plus instrumental noise.

However, some subtleties undermine the conclusions drawn under these assumptions.\footnote{Several studies performing these analyses already acknowledge the potential impact of these subtleties on their conclusions.} For instance, it is unclear whether, in the output of a realistic global fit, the correlations between the reconstruction errors of the resolvable sources and those of the stochastic components are negligible. If not, the ``subtraction'' of the resolvable sources propagates their errors into the stochastic floor, increasing its uncertainties beyond expectations and, in turn, worsening the stochastic-component separation. Conversely, a loud cosmological stochastic signal can drastically reduce the number of resolvable sources~\cite{Braglia:2024siw} and degrade their reconstruction, again increasing the uncertainties of the stochastic floor and, in turn, worsening the component separation.

This is the key point of this work: each state-of-the-art template for the astrophysical stochastic signals is derived independently, considering a single source population plus instrumental noise; the resolvability of its sources is assessed against the instrumental noise and, at most, the unresolved signal of the population itself~\cite{Karnesis:2021tsh,Pozzoli:2023kxy,Babak:2023lro,Caliskan:2025esi}.

Conceptually, the parametric template $S_X(f;\vec{\theta}^{\rm eff}_X)$ of the stochastic signal produced by the population $\mathrm{Pop}_X$ of a given source class $X$ (e.g., Galactic and extragalactic binaries, or EMRIs) is obtained through the following recipe:
\begin{enumerate}
    \item Generate synthetic catalogs of $\mathrm{Pop}_X$ spanning the parameter space of the population model;
    \item Simulate the corresponding LISA data, $d_{\rm Tot} = d_X + d_{\rm Instr}$, where $d_{\rm Instr}$ is a realization of the instrumental noise;\footnote{In principle, the procedure can be repeated over multiple realizations of the instrumental noise.}
    \item Run the reconstruction pipeline for $\mathrm{Pop}_X$ (or a proxy of it) on $d_{\rm Tot}$, and denote by $d^{\rm Res}_X$ the part of the data attributed to the resolved sources;
    \item Given the model power spectral density (PSD) of the instrumental noise, $S_{\rm Instr}(f;\vec{\theta}_{\rm Instr})$, find a parametric function $S_X(f;\vec{\theta}^{\rm eff}_X)$ such that $S_{\rm Instr} + S_X$ provides a good fit to the power spectrum of the residual data $d_{\rm Tot} - d^{\rm Res}_X$;
    \item Adopt $S_X(f;\vec{\theta}^{\rm eff}_X)$ as the parametric template for the stochastic signal of $\mathrm{Pop}_X$.
\end{enumerate}
The parameters $\vec{\theta}^{\rm eff}_X$ are therefore effective: they are not the physical parameters of the population model, but geometrical parameters describing the frequency shape of the resulting stochastic signal, such as its amplitude, spectral tilt, and characteristic frequencies. For Galactic binaries, this procedure yields the template of \cref{eq:foreground_noise}.

It is broadly understood that the resolved component $d^{\rm Res}_X$ obtained in step~3 strongly depends on the stochastic-floor contribution due to the unresolved sources of $\mathrm{Pop}_X$, and vice versa~\cite{Karnesis:2021tsh,Digman:2022jmp,Toubiana:2026yml,Criswell:2026xqk}. It is also understood that changes in the instrumental noise affect this stochastic floor, and hence $d^{\rm Res}_X$ and $S_X(f;\vec{\theta}^{\rm eff}_X)$; however, the template is expected to be flexible enough to absorb reasonable changes in the noise through its effective parameters. Whether $S_X(f;\vec{\theta}^{\rm eff}_X)$ remains valid when other stochastic signals are present in the data has instead received less attention. Such signals raise the level of the stochastic floor against which the resolvability of the $\mathrm{Pop}_X$ sources is assessed, thereby modifying $d^{\rm Res}_X$ and, in turn, the residual that the template is meant to describe. In other words, the residual of $\mathrm{Pop}_X$ is not a property of the population alone, but a functional of the rest of the stochastic floor, $S_X=\mathcal{S}_X\big[S_{\rm Instr}+\sum_{Y\neq X}S_Y\big]$, whereas the recipe above evaluates it at $\mathcal{S}_X[S_{\rm Instr}]$. The standard data model, in which the PSD of the stochastic floor is a sum of independently derived templates, $S_{\rm Instr}+\sum_X S_X(f;\vec{\theta}^{\rm eff}_X)$, therefore neglects a coupling between the stochastic components.

This coupling is not unknown. In a global analysis, all source classes contribute to the confusion against which each source is resolved~\cite{Robson:2017ayy}. Ref.~\cite{Perego:2025bif} computes numerically the unresolved signals of several coexisting astrophysical populations, evaluating the signal-to-noise ratio (SNR) of each source against the instrumental noise plus the residuals of all the populations, but it does not compare them with the single-population case, nor does it fit them with templates. Ref.~\cite{Braglia:2024siw} shows that a strong primordial signal drastically reduces the number of resolvable GBs, and anticipates a possibly significant impact on their confusion signal, without computing it. To our knowledge, however, the modification of the stochastic-signal template of a population induced by another stochastic component has not been quantified, and the parametric templates used for the component separation do not account for it. Nor has the relevance of these modifications for the stochastic-component separation and its scientific interpretation been investigated.

Here we show that, in general, the template does not remain valid, and we quantify the resulting bias in some illustrative examples. For concreteness, we consider a population of GBs, described by the commonly used template of \cref{eq:foreground_noise}, together with a cosmological stochastic signal. We nevertheless expect the qualitative result, namely that significant biases can arise in the reconstructed parameters of the stochastic components, to hold for any combination of non-negligible stochastic contributions. As we will demonstrate, for some cosmological signal scenarios these biases lead to systematic errors that are much larger than the statistical errors that have been estimated in several reconstruction forecasts.

The remainder of this manuscript is structured as follows. In \cref{sec:models} we introduce the models used to inject and to reconstruct the instrumental noise, the astrophysical stochastic signal of the GBs, and the cosmological stochastic signal. In \cref{sec:injection} we describe our test: the standard forecasting approach, the iterative bright-source subtraction, the reference and realistic data sets, the parameter reconstruction, and the bias measures. \Cref{sec:results} presents our results, both for a peaked and for a flat cosmological stochastic signal. We discuss the results and possible mitigation strategies in \cref{sec:discussion}. \Cref{app:JS} discusses an alternative distance measure, and \cref{app:full_posteriors} collects the full posterior distributions.

\section{Data model: injection and reconstruction}\label{sec:models}

We introduce the semi-analytical models used throughout this work to describe LISA's instrumental noise, the GB stochastic signal, and the cosmological component. For each of them, we specify how it is injected in the simulated data and how it is modeled in the parameter reconstruction. These models provide the standard framework employed in forecasting studies and searches for stochastic signals.

LISA's interferometric measurements are combined through
time-delay interferometry (TDI) to suppress laser frequency
noise~\cite{Tinto:2020fcc}. From the Michelson-like TDI
observables $X$, $Y$, and $Z$, one can construct the
noise-orthogonal channels $A$, $E$, and $T$ in the
equal-arm and identical-noise approximation. In this work,
we adopt the TDI-1.5 observables and restrict our analysis
to the $A$ channel, with the $E$ channel providing
equivalent sensitivity.

We define each stochastic GW component either in terms of its one-sided TDI $A$-channel PSD, $S(f)$, or in terms of its dimensionless spectral energy density, $\OmGW(f)$. For an isotropic, stationary and unpolarized signal, the two are related by~\cite{Mingarelli:2019mvk}
% \footnote{
% While Ref.~\cite{Mingarelli:2019mvk} adopts a one-sided PSD convention, we adopt a two-sided convention, accounting for the relative factor of two in this relation.
% }
\begin{equation}\label{eq:omega_sh}
    h^2\OmGW(f) = \frac{4\pi^{2}}{3(H_0/h)^2}\,f^{3}\frac{S(f)}{\mathcal{R}(f)}\ ,
\end{equation}
where $h$ is the dimensionless Hubble parameter, defined by $H_0 = 100\,h~\mathrm{km\,s^{-1}\,Mpc^{-1}}$ and $\mathcal{R}(f)$ is the response of the $A$ (or, equivalently, $E$) TDI
channel, averaged over sky directions and summed over the two polarizations. 
We adopt the analytical approximation~\cite{Smith:2019,Flauger:2020qyi,Babak:2021mhe}
\begin{equation}
    \mathcal{R}(f)=
    % \frac{1}{2} % code convention
    \frac{9}{20}
    \frac{\left(4x\sin{x}\right)^2}{1+\left(3x/4\right)^2}\,,
\end{equation}
where $x\equiv f/f_\ast$, with $f_\ast\equiv c/(2\pi L)$
the characteristic transfer frequency, $L=2.5\cdot10^{6}~
\mathrm{km}$ the LISA arm length, and $c$ the speed of light.
Below 10~mHz
this approximation agrees with the exact response to within 5\%.
The term $S_h(f)\equiv S(f)/\mathcal{R}(f)$ is the strain PSD of each polarization.

\subsection{Instrumental noise}\label{subsec:noise}

The noise PSD of the $A$ and $E$ TDI channels, in fractional-frequency units, can be written in the following form \cite{Babak:2021mhe,LISA:2024hlh}:
\begin{equation} \label{eq:S0_LISA}
    S_0 = 8 \sin(x)^2\left[
    2 S_\text{pm} \left(3+2\cos(x)+\cos(2x)\right)
    +S_\text{op}\left(2+\cos(x)\right)
    \right]\ ,
\end{equation}
where
\begin{align}\label{eq:S0_LISA_comp}
    S_\text{pm}(f) &= S_a \left[1+\left(\frac{0.4~\text{mHz}}{f}\right)^2\right]
    \left[1+\left(\frac{f}{8~\text{mHz}}\right)^4\right]
    (2\pi f)^{-4}
    \left(\frac{2\pi f}{c}\right)^2 ,\\
    S_\text{op}(f) &= S_i \left[1+\left(\frac{2~\text{mHz}}{f}\right)^4\right]
    \left(\frac{2\pi f}{c}\right)^2 
\end{align}
are the acceleration and interferometric components, respectively.
% Here, $f_*\equiv c/2\pi L$ is the transfer frequency, $L$ is LISA's arm length, and $x \equiv  f/f_*$. 
$S_a$ and $S_i$ denote the acceleration and interferometric noise PSDs.
Note that this PSD is not sky-averaged (see above).

This characterization of LISA's instrumental noise is the commonly used analytic approximation, capturing the two dominant contributions---acceleration and interferometric noise---with just two parameters, $S_a$ and $S_i$. In particular, it assumes identical and uncorrelated noise PSDs in all links, and an equal-arm constellation with fixed arm length $L$.

We use this noise model both for the injection and the reconstruction. Specifically, for the injection, the instrumental noise is simulated as a Gaussian realization with PSD $S_0$ in \cref{eq:S0_LISA}, where we take $S_a=(3\cdot10^{-15}~\mathrm{m\,s^{-2}})^2~\mathrm{Hz}^{-1}$ and $S_i=(1.5\cdot10^{-11}~\mathrm{m})^2~\mathrm{Hz}^{-1}$ as indicated in the Red Book~\cite{LISA:2024hlh}.
For the reconstruction, we assume the same model and fit for $S_a$ and $S_i$.

\subsection{Astrophysical signal}\label{subsec:GB}

As discussed in \cref{sec:introduction}, we expect the bias highlighted in this work to affect any template for the astrophysical stochastic signal of a population consisting of both resolvable and unresolvable sources, whenever the template is applied in the presence of other sizable stochastic components. For concreteness, we consider the GB population as a representative case.

\subsubsection{Injection: GB population}\label{subsec:population}

We take the GB population from the training set of the GB catalog of the second LISA Data Challenge (LDC2a), codenamed \emph{Sangria}~\cite{MockLISADataChallengeTaskForce:2009wir,LDC_Sangria_2020,lejeune:2022,Baghi:2022ucj}, designed by the LISA Consortium to test data-analysis pipelines in a realistic setting. The catalog contains about $3\cdot10^{7}$ Galactic white-dwarf binaries~\cite{Nelemans:2013yg,Korol:2017qcx,Korol:2020lpq}, of which $2.6\cdot10^{7}$ are detached and $3\cdot10^{6}$ are interacting. We retain only the detached binaries, having verified in a few representative cases that including the interacting ones does not significantly affect our results, and we restrict the analysis to this single realization of the population. From this catalog, we generate frequency-domain data with the \texttt{gwg} package~\cite{Karnesis:2021tsh}, which computes the GB waveforms with \texttt{FastGB}~\cite{Cornish:2007if}, as implemented in the \texttt{GBGPU} package~\cite{Katz:2022izt}, and generates the instrumental noise according to \cref{subsec:noise}. Since the waveforms are computed directly from the catalog parameters, we are free to choose the observation time, which we set to $T_\mathrm{obs}=$~\years~yr.

These data contain both individually resolvable and unresolvable binaries: the latter constitute the astrophysical component of our stochastic floor. Which binaries are resolvable depends on the level of the whole stochastic floor, including the instrumental noise and any other stochastic component present in the data. The procedure used to separate the two sets is described in \cref{subsec:IBSS}.

\subsubsection{Reconstruction: template for the GB stochastic signal}
For a large, stationary population of quasi-circular binaries whose evolution is driven by GW emission, the stochastic strain PSD of the whole population, comprising both resolvable and unresolvable binaries, follows the power law \cite{Nissanke:2012eh,Cornish:2017vip}
\begin{equation}\label{eq:galactic_powerlaw}
    S_h(f) \propto f^{-7/3}.
\end{equation}
After the resolvable binaries are removed, the remaining signal acquires a different spectral shape, since source resolvability varies across frequency, reflecting both the binaries' distribution and LISA’s sensitivity.
This shape is typically modeled phenomenologically, with an exponential suppression~\cite{Robson:2018ifk,Karnesis:2021tsh} or a broken power law~\cite{Boileau:2021sni,Boileau:2021gbr}.
Such parametrizations have been shown to accurately fit the stochastic signal of the unresolved binaries. However, they have been validated under a common assumption: that the instrumental noise is the only other sizable component of the stochastic floor.\footnote{
    This assumption is not specific to the GB stochastic signal template considered here: Ref.~\cite{Pozzoli:2023kxy} neglects the Galactic signal when computing the EMRI stochastic signal, and Ref.~\cite{Caliskan:2025esi} assesses the resolvability of massive black hole binaries against instrumental noise alone.
    An exception is Ref.~\cite{Perego:2025bif}, which jointly computes the unresolved signals of several astrophysical populations, but neither constructs parametric templates nor tests existing ones.
    Ref.~\cite{Schult:2026mei} investigates biases in the spectral separation of double white dwarf and cataclysmic variable signals, without accounting for their mutual impact on source resolvability.
    }

To quantify the bias induced by this assumption, we focus on the GB population, for which we adopt the template~\cite{Karnesis:2021tsh}
\begin{equation}
\label{eq:foreground_noise}
    S_\mathrm{ast}(f) =
    \underbrace{
        \Afg \left(\frac{f}{1~\text{mHz}}\right)^t
        \vphantom{\left(\frac{1}{2}\right)}
    }_\text{GB evolution}
    \underbrace{
        e^{-\left(\frac{f}{f_1}\right)^\alpha}
        \vphantom{\left(\frac{1}{2}\right)}
    }_\text{stoch.\ loss}
    \underbrace{
        \frac{1}{2}\left(1+\tanh\left(\frac{f_k-f}{f_2}\right)\right)
    }_\text{$f>f_k$ resolvability}\, ,
\end{equation}
where $\Afg$ is the amplitude, $t$ is the tilt, $\alpha$ controls the smoothness of the exponential cutoff, $f_{1,2}$ are roll-off frequencies, and $f_k$ is the knee frequency.\footnote{Since $S_\mathrm{ast}$ is the PSD of the $A$ channel, whose response scales as $\mathcal{R}(f)\propto f^4$ at low frequencies, the power -7/3 in \cref{eq:galactic_powerlaw} corresponds to $t=5/3$.}  This template generalizes, with a free spectral tilt, the one commonly adopted in LISA forecasts to separate the astrophysical stochastic signal of GBs from the other stochastic components.

The template is an instance of the effective templates $S_X(f;\vec{\theta}^{\rm eff}_X)$ discussed in \cref{sec:introduction}, with $S_X\equiv S_\mathrm{ast}$ for $X=$~GBs. Its six parameters do not describe the underlying population, but the spectral shape of the residual left after the subtraction of the resolvable binaries. Unlike for the instrumental noise and the cosmological signal, the injected and reconstructed descriptions of this component therefore differ (see \cref{tab:injection,tab:reconstruction}): a population of individual binaries is injected, while an effective template is fitted to its unresolved part. In the reconstruction, all six parameters are left free.

\subsection{Cosmological signal}\label{subsec:CGWB}

For the cosmological stochastic signal, the injection and the reconstruction use the same template: the signal is injected as a Gaussian realization of the PSD obtained from the template via \cref{eq:omega_sh}, and the template parameters are fitted in the reconstruction. We consider two templates.

\begin{table}[!tbp]
    \centering
    \caption{Injection: input values of each component. Cosmological parameters are logarithmically spaced. }
    \label{tab:injection}
    \renewcommand{\arraystretch}{1.3}\setlength{\tabcolsep}{6pt}
    \begin{tabular}{l l l l}
        \hline
        Component & Injection & Parameter & Value(s) \\
        \hline
        All & --- & $T_\mathrm{obs}$ & \years\ yr\\
        \hline
        \multirow{2}{*}{Instrumental noise} & \multirow{2}{*}{Gaussian, \cref{eq:S0_LISA}}
            & $S_a$ & $(3\cdot10^{-15}~\mathrm{m\,s^{-2}})^2\,\mathrm{Hz}^{-1}$ \\
            & & $S_i$ & $(1.5\cdot10^{-11}~\mathrm{m})^2\,\mathrm{Hz}^{-1}$ \\
        \hline
        Galactic binaries & \emph{Sangria} catalog
            & $N_\mathrm{GB}$ & $2.6\cdot10^{7}$ (detached) \\
        \hline
        \multirow{3}{*}{Cosmological (bump)} & \multirow{3}{*}{Gaussian, \cref{eq:CGWB}}
            & $\Abg$ & $[5\cdot10^{-11},5\cdot10^{-8}]$, 4 values \\
            & & $f_p$ & $[3\cdot10^{-4},8\cdot10^{-3}]$~Hz, 8 values \\
            & & $\rho$ & $10^{-2}$, $10^{-1}$ \\
        \hline
        Cosmological (flat) & Gaussian, \cref{eq:flat}
            & $\Abg$ & $[1.25\cdot10^{-11},5\cdot10^{-10}]$, 9 values \\
        \hline
    \end{tabular}
\end{table}

\begin{table}[!tbp]
    \centering
    \caption{Reconstruction: model and free parameters of each component.}
    \label{tab:reconstruction}
    \renewcommand{\arraystretch}{1.3}\setlength{\tabcolsep}{4pt}
    \begin{tabular}{l l l}
        \hline
        Component & Model & Free parameters \\
        \hline
        Instrumental noise & \cref{eq:S0_LISA} & $S_a$, $S_i$ \\
        Resolvable GBs & subtracted, $\mathrm{SNR}_\mathrm{th}=$~\SNRthr & --- \\
        Unresolved GBs & \cref{eq:foreground_noise}, effective & $\Afg$, $t$, $\alpha$, $f_1$, $f_2$, $f_k$ \\
        Cosmological (bump) & \cref{eq:CGWB} & $\Abg$, $f_p$, $\rho$ \\
        Cosmological (flat) & \cref{eq:flat} & $\Abg$ \\
        \hline
    \end{tabular}
\end{table}

The first is a log-normal bump motivated by inflation~\cite{LISACosmologyWorkingGroup:2024hsc},
\begin{equation} \label{eq:CGWB}
    h^2\OmGW(f) = \Abg \exp\left[-
    \frac{1}{2\rho^2}\log_{10}^2\left(\frac{f}{f_p}\right)\right] ,
\end{equation}
where $\Abg$, $f_p$, and $\rho$ determine the amplitude, peak frequency, and width of the signal, respectively. We adopt this minimal three-parameter model for its simplicity, while the qualitative conclusions on the induced bias are expected to hold for a broad class of cosmological spectra. Moreover, its localized spectral peak allows us to isolate in frequency the origin of the bias.

We consider two representative widths, $\rho = 10^{-2}$ and $10^{-1}$, corresponding to a narrow and a wider peak, both much narrower than the astrophysical stochastic signal. For each width, we generate injections on an $8\times4$ grid of peak frequencies and amplitudes, logarithmically spaced in the ranges $f_p \in [3 \cdot 10^{-4},8\cdot10^{-3}]$~Hz and $\Abg \in [5\cdot10^{-11}, 5\cdot10^{-8}]$. 

The second template is a flat spectrum,
\begin{equation}\label{eq:flat}
    h^2\OmGW = \Abg\, .
\end{equation}
Whereas the peaked template isolates the effect of the bright-source subtraction within a narrow frequency band, the flat one probes an injection extending over the whole frequency range, with a single cosmological parameter. Approximately flat spectra are moreover physically motivated in a different class of models, including standard slow-roll inflation and cosmic defects~\cite{Caprini:2018mtu}. For this template, we consider nine injections uniformly distributed in log-amplitude over the range $\Abg\in [1.25\cdot10^{-11},5\cdot10^{-10}]$.

\subsection*{Injection and reconstruction summary}
\begin{figure}[!tbp]
    \centering
    \includegraphics[width=0.6\linewidth]{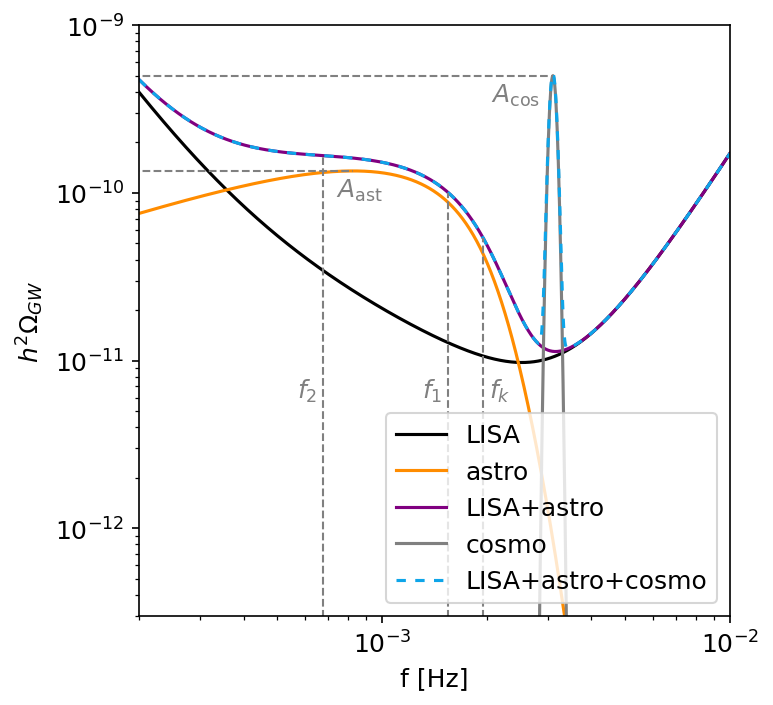}
    \caption{Spectra of the stochastic components for representative parameter values: instrumental noise (black), the astrophysical template of \cref{eq:foreground_noise} (orange) combined with the instrumental noise (purple), the log-normal bump of \cref{eq:CGWB} (gray), and their sum (dashed blue). The instrumental noise is evaluated using the values of $S_a$ and $S_i$ reported in \cref{tab:injection}. The astrophysical template parameters are approximately those reported in \cite{Karnesis:2021tsh}:
    $\Afg = 10^{-41}/\mathrm{Hz}$,
    $t = 5/3$,
    $\alpha = 1.56$,
    $f_1 = 1.55$~mHz,
    $f_2 = 0.677$~mHz,
    and $f_k = 1.94$~mHz. 
    The log-normal bump parameters are
    $f_p = 3.1$~mHz,
    $\Abg = 5\cdot10^{-10}$,
    and $\rho = 10^{-2}$.
    The dashed gray lines indicate the characteristic amplitudes and frequencies of the templates.}
    \label{fig:templates}
\end{figure}

\Cref{tab:injection} summarizes how each component is injected, and with what input values.  \Cref{tab:reconstruction} lists the models and free parameters used in the reconstruction. \Cref{fig:templates} shows the spectra of the instrumental noise, of the astrophysical template of \cref{eq:foreground_noise}, and of the log-normal bump of \cref{eq:CGWB}, for representative input values of their parameters.

\section{Measuring the bias}\label{sec:injection}

In this section, we describe the methodology adopted to test the assumption discussed in \cref{sec:introduction}, namely that the astrophysical stochastic-signal template remains valid in the presence of other stochastic components.
We first elaborate on this assumption (\cref{subsec:standard}), then describe the bright-source subtraction procedure (\cref{subsec:IBSS}), the construction of the two data sets to be compared (\cref{subsec:measuring_the_bias}), the parameter reconstruction (\cref{subsec:reconstruction}), and the measures adopted to quantify the resulting bias (\cref{subsec:bias_measures}).

\subsection{The standard forecasting approach}\label{subsec:standard}

Current forecasts of LISA's ability to detect and reconstruct a cosmological stochastic signal~\cite{Caprini:2019pxz,Flauger:2020qyi,Boileau:2020rpg,Caprini:2024hue,Blanco-Pillado:2024aca,LISACosmologyWorkingGroup:2024hsc,Hindmarsh:2024ttn,Kume:2024xvh,Dimitriou:2026agw} share a common structure. The data are assumed to have been cleaned of all resolvable sources, and the remaining stochastic floor is simulated directly as a Gaussian realization of the sum of the instrumental noise, the astrophysical templates $S_X(f;\vec{\theta}^{\rm eff}_X)$, and the cosmological signal. The same templates are then used to separate and reconstruct the individual components. Since each $S_X$ is derived for a single population in the presence of instrumental noise only (see \cref{sec:introduction}), and is then used unchanged in data that contain other stochastic components, this procedure implicitly assumes that the residual of each astrophysical population is unaffected by the other stochastic components, and in particular by the cosmological one.

Various studies have already investigated how an imperfect modeling or subtraction of the astrophysical stochastic signal affects the reconstruction of a weaker stochastic signal. Ref.~\cite{Boileau:2021sni} assessed the separation of the Galactic, extragalactic, and cosmological stochastic signals using a phenomenological model of the Galactic one, including its annual modulation. Ref.~\cite{Rosati:2024lcs} tested stochastic-signal recovery on global-fit residuals, showing that non-Gaussian features left by imperfect source subtraction can bias the inference and produce false detections. More recently, Ref.~\cite{Guan:2026qsd} used GB subtraction residuals from a source catalog to quantify their spectral degeneracy with a flat cosmological stochastic signal, and the resulting bias or loss of precision. While these studies account for the astrophysical stochastic signal or for imperfections in source subtraction, they do not consider how the presence of a cosmological signal itself affects the resolvability of Galactic binaries, thereby changing the residual that must subsequently be separated from it.

%Various studies have already investigated the impact of imperfect modeling of the astrophysical stochastic signal on the recostruction of a weaker stochastic signal. Ref.~\cite{Boileau:2021sni} assessed the separation of Galactic, astrophysical, and cosmological backgrounds using a phenomenological model of the Galactic foreground, including its annual modulation. Ref.~\cite{Rosati:2024lcs} tested stochastic-signal recovery on global fit residuals, showing that non-Gaussian features left by imperfect source subtraction can bias the inference and produce false detections. More recently, Ref.~\cite{Guan:2026qsd} used GB subtraction residuals from a source catalog to quantify their spectral degeneracy with a flat cosmological stochastic signal, and the resulting bias or loss of precision. While these studies account for foreground contamination or imperfections in source subtraction, they do not consider how the presence of a cosmological signal itself affects the resolvability of Galactic binaries, thereby changing the residual that must subsequently be separated from it.

We test this assumption by comparing two cases that differ only in the set of GBs classified as resolvable. In the \emph{reference} case, the binaries are resolved as if the cosmological signal were absent, as implicitly assumed in the standard approach. In the \emph{realistic} case, the cosmological signal is present when the resolvable binaries are identified and subtracted. Both cases are analyzed with the same templates, priors, and sampler, so that any difference between the resulting posteriors can be attributed to the change in source resolvability alone. This difference quantifies a systematic error that is neglected in current forecasts.

\subsection{Iterative bright-source subtraction}\label{subsec:IBSS}

In the LISA data analysis, the resolvable sources will be separated from the stochastic floor by the global fit, which performs a joint Bayesian inference of the resolvable sources, the stochastic signals, and the instrumental noise, typically combining blocked-Gibbs sampling with trans-dimensional techniques~\cite{Littenberg:2020bxy,Littenberg:2023xpl, Strub:2023zxl, Strub:2024kbe, Katz:2024oqg, Deng:2025wgk}. These pipelines are computationally too expensive for the exploratory study presented here, which involves several tens of injections. We therefore adopt the simplified iterative procedure of Refs.~\cite{Timpano:2005gm,Karnesis:2021tsh}, based on the SNR of each individual source.

The procedure alternates two steps. First, the level of the stochastic floor is estimated by smoothing the power spectrum of the data, which contain the instrumental noise, the signals of all binaries not yet subtracted, and, if present, the cosmological signal. Second, the SNR of each binary is computed against this floor; the binaries whose SNR exceeds a threshold $\mathrm{SNR}_\mathrm{th}$ are classified as resolvable, and their waveforms are subtracted from the data. Since the subtraction lowers the floor, additional binaries may then cross the threshold, and the two steps are repeated on the residual data until no further binary becomes resolvable. We refer to this procedure as iterative bright-source subtraction (\iterativesubtraction). Its outputs are the set of resolved binaries and the residual data, which contain the instrumental noise, the unresolved binaries and, if present, the cosmological signal.

We adopt $\mathrm{SNR}_\mathrm{th}=$~\SNRthr\ and estimate the floor with a running median over 2000 frequency bins. This window is chosen to trace the overall floor while preserving its spectral shape around the narrow cosmological signal. The observation time is $T_\mathrm{obs}=$~\years~yr. With more years of observation, more binaries become resolvable and the knee of the astrophysical stochastic signal moves to lower frequencies~\cite{Karnesis:2021tsh}. We therefore expect the region of maximal bias to move accordingly, while the underlying mechanism remains unchanged.

\iterativesubtraction\ assumes that all sources above threshold are perfectly identified and subtracted, thereby neglecting parameter-estimation errors, source confusion, and non-ideal noise conditions~\cite{Robson:2017ayy}. The mechanism studied here, namely that a higher stochastic floor makes fewer sources resolvable, is however not specific to \iterativesubtraction, and we expect it to be present in any procedure that separates resolvable sources from the stochastic floor, including the global fit. \iterativesubtraction\ is thus well suited to the goals of this exploratory study.

\subsection{Reference and realistic cases: injecting before and after subtraction}\label{sec:measuring_bias}\label{subsec:measuring_the_bias}

For each cosmological injection, we build two data sets from the same three ingredients: the GB data $d_\mathrm{GB}$ generated from the \emph{Sangria} catalog (\cref{subsec:population}), a realization $d_\mathrm{Instr}$ of the instrumental noise, and a realization $d_\mathrm{cos}$ of the cosmological signal. The same $d_\mathrm{GB}$, $d_\mathrm{Instr}$, and $d_\mathrm{cos}$ enter both data sets, which differ only in the stage at which $d_\mathrm{cos}$ is included (see \cref{fig:scheme}):
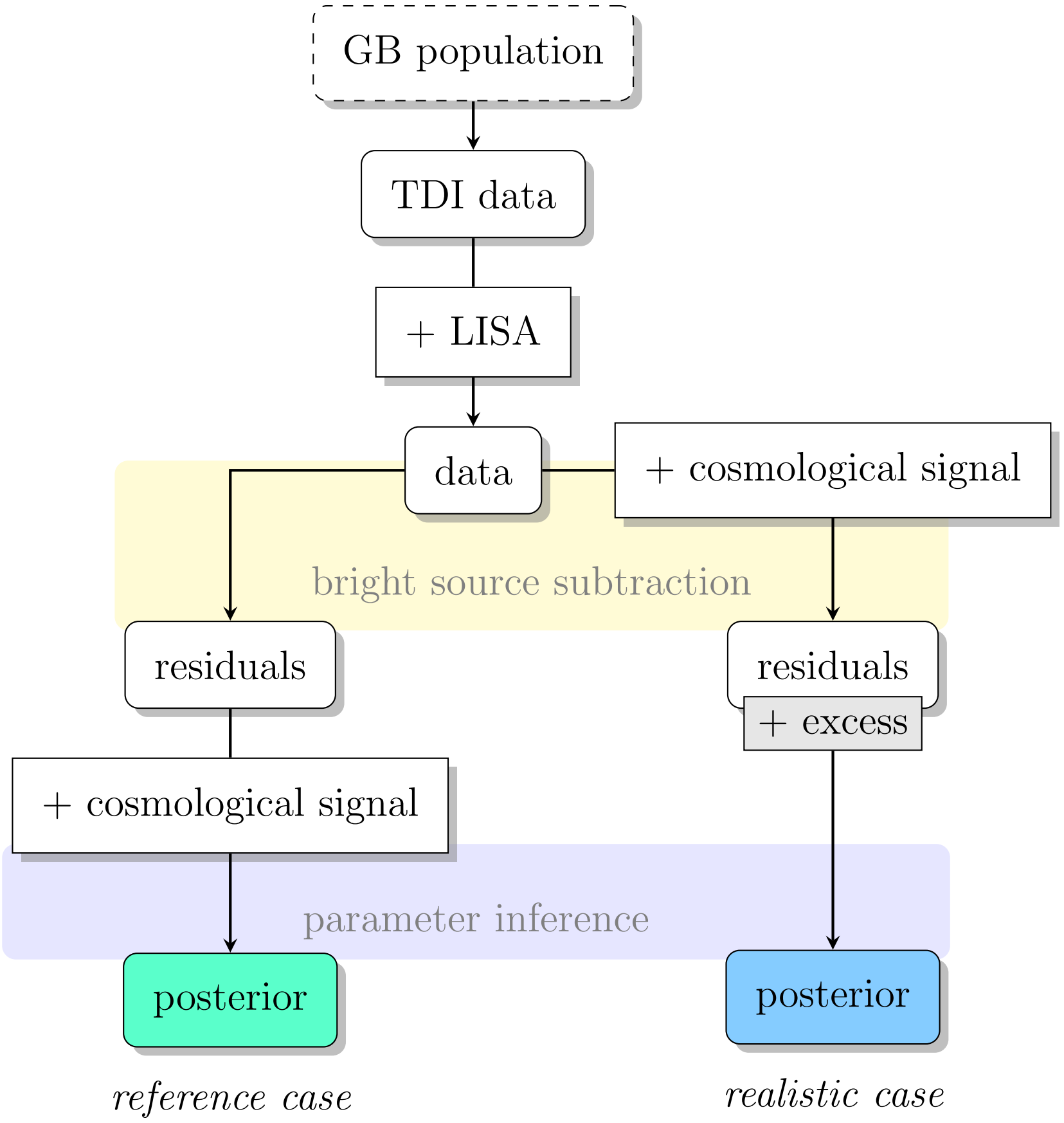
\begin{figure}[!tbp]
    \centering
    \begin{tikzpicture}[node distance=2cm]
% grid
% \draw[help lines, step=.5cm,gray!50] (-3,0)grid(3,-8);

% population
\node (d) [box] {data};
\node (lisa) [box,rounded corners=0pt,above=5mm of d] {+ LISA};
\node (tdi) [box,above=5mm of lisa] {TDI data};
\node (pop) [box,dashed,above=5mm of tdi] {GB population};

\node (cosmo) [box, rounded corners=0pt,right of=d,xshift=17mm] {+ cosmological signal};
\node (ph0) [left of=d,xshift=-5mm] {};

\node (n0)  [box, below of=ph0] {residuals};
\node (n) [box,
    below of=cosmo,
    footer=+ excess
    ] {residuals};

\node (cosmo0) [box, rounded corners=0pt, below=5mm of n0] {+ cosmological signal};

\node (ph) [below=8.2mm of n] {};

\node (p0)  [box,
    fill=unbiasedLight,
    below of=cosmo0,
    % footer=unbiased,
    ] {posterior};
\node (p) [box,
    fill=biasedLight,
    below of=ph,
    % footer=biased,
    ] {posterior};

\node[below=2mm of p0,font=\itshape] {reference case};
\node[below=2mm of p,font=\itshape] {realistic case};

% lines
\draw [arrow] (pop) -- (tdi);
\draw [arrow] (tdi) -- (lisa) -- (d);
\draw[arrow] (d) -- (ph0.center) -- (n0);
\draw[arrow] (n0) -- (cosmo0) -- (p0);

\draw[thick] (d) -- (cosmo);
\draw[arrow] (cosmo) -- (n);
\draw[arrow] (n-footer) -- (p);

% background
\begin{scope}[on background layer]
\tikzset{myfit/.style={dashed,gray,rounded corners,
inner sep=1mm}}
\node[myfit,fill=yellow!20,
    fit=($(n0.west |- d)$) (n.north east),
    label={[gray,yshift=-4mm]center:bright source subtraction}
    ]{};
\node[myfit,fill=blue!10,
    fit=(cosmo0.south west) (p.north east),
    label={[gray,yshift=-2mm]center:parameter inference}
    ]{};
\end{scope}

\end{tikzpicture}
    \caption{Schematic representation of the method adopted to measure the effect of a cosmological signal on the bright-source subtraction. The LISA instrumental noise is added to TDI data generated from a population of GBs. The cosmological signal is injected either before the removal of bright sources (right, realistic case) or after it (left, reference case reproducing the standard assumption). The posteriors resulting from the parameter reconstruction in the two cases are then compared. For details, see the main text.}
    \label{fig:scheme}
\end{figure}
\begin{itemize}
    \item \emph{Realistic case (pre-subtraction).} The cosmological signal is included before the bright-source subtraction: \iterativesubtraction\ is applied to $d_\mathrm{GB}+d_\mathrm{Instr}+d_\mathrm{cos}$, so that the floor against which resolvability is assessed contains the cosmological signal.
    \item \emph{Reference case (post-subtraction).} \iterativesubtraction\ is applied to $d_\mathrm{GB}+d_\mathrm{Instr}$, and $d_\mathrm{cos}$ is added to the resulting residual. The set of resolved binaries is therefore the one obtained in the absence of the cosmological signal, as implicitly assumed in the standard approach. This case cannot be realized with real data, but it reproduces the standard assumption for the same population, noise, and cosmological signal as the realistic case.
\end{itemize}
Raising the stochastic floor can only lower the SNR of a binary. The binaries resolved in the realistic case are therefore a subset of those resolved in the reference case, and the two residuals differ by the summed signals of the binaries that are resolvable in the reference case but not in the realistic one. We refer to these as the binaries \emph{rendered unresolvable} by the cosmological signal. The resulting reduction in the number of resolvable GBs was found in Ref.~\cite{Braglia:2024siw} by adding a primordial signal to the noise; here we also follow its consequence on the unresolved signal.

The impact of an additional cosmological component on the resolvability of GBs can be understood from a simple argument. Let $S_{\mathrm{ref}}(f)$ denote the stochastic floor in the reference case, including instrumental noise and the contribution from unresolved binaries, and let $s_i$ be the SNR of the $i$-th binary evaluated against this floor. In the nearly monochromatic approximation, neglecting the additional contribution from binaries rendered unresolvable, the presence of a cosmological signal reduces the SNR by a factor $[1+S_{\mathrm{cos}}(f_i)/S_{\mathrm{ref}}(f_i)]^{-1/2}$.

Consequently, binaries satisfying the condition
\begin{equation}\label{eq:snr_window}
    1 < \frac{s_i}{\mathrm{SNR}_{\mathrm{th}}} <
    \sqrt{1+\frac{S_{\mathrm{cos}}(f_i)}
    {S_{\mathrm{ref}}(f_i)}}
\end{equation}
are expected to become unresolvable in the presence of the cosmological signal. For weak cosmological signals, this effect is restricted to binaries close to the resolvability threshold, whereas stronger signals can affect a substantially wider range of the binary population. The resulting excess further increases the stochastic floor, potentially reducing the resolvability of additional binaries.
The magnitude and spectral shape of the excess therefore depend not only on the cosmological signal but also on the distribution of Galactic binaries in frequency and SNR. Its impact on the reconstruction of the individual stochastic components is investigated numerically in the following sections.

\begin{figure}[!tbp]
    \centering
    \includegraphics[width=0.6\linewidth]{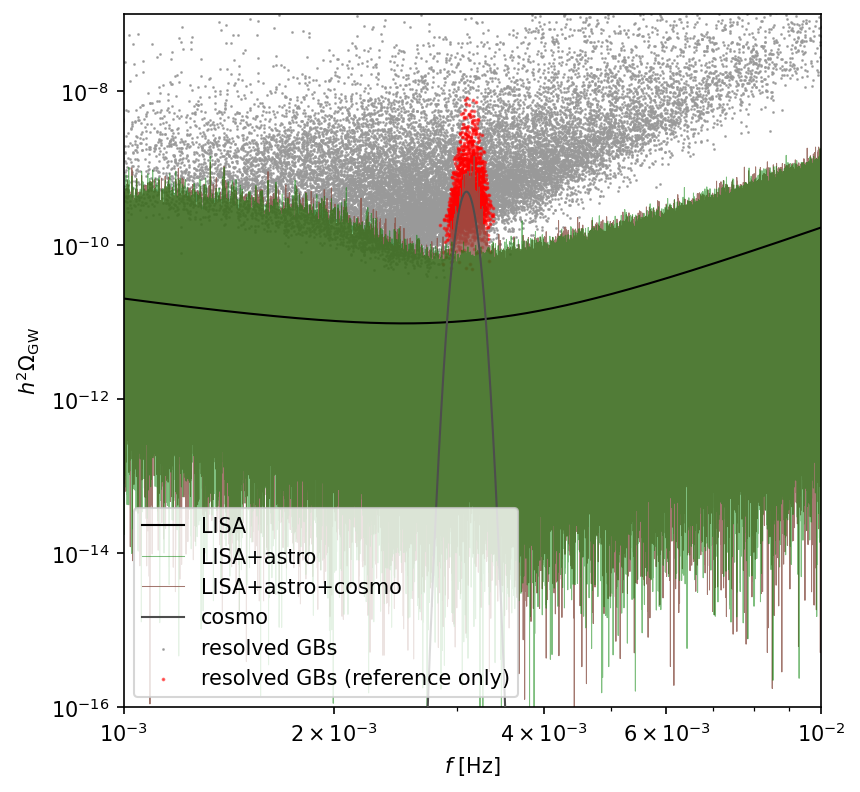}
    \caption{Comparison of the residuals in the realistic (brown) and reference (green) cases, for a representative cosmological injection with $f_p=3.1$~mHz, $\Abg=5\cdot10^{-10}$, and $\rho=10^{-2}$ (dark gray). An excess in the residual is visible around the peak of the cosmological injection. The resolvable GBs are shown in light gray, whereas the GBs that become unresolvable due to the cosmological signal are highlighted in red and constitute the source of the excess.}
    \label{fig:residual}
\end{figure}

\Cref{fig:residual} shows the two residuals for the representative injection of \cref{fig:templates}. The realistic residual displays an excess around the peak of the cosmological signal, produced by the binaries rendered unresolvable, which are highlighted in the figure. In the realistic case, this excess must be described either by the astrophysical template of \cref{eq:foreground_noise}, which was designed for the residual of the Galactic population in isolation, or by the cosmological template. This is the origin of the bias quantified in \cref{sec:results}.

Our reference case does not coincide exactly with the standard approach, in two respects. First, the GB residual is not a Gaussian realization of \cref{eq:foreground_noise}, but the actual residual of the \emph{Sangria} population, which the template is designed to fit; the Gaussianity checks of \cref{subsec:reconstruction} support treating the two as equivalent for our purposes. Second, many forecasts vary only the amplitude of the astrophysical template, assuming its spectral shape to be known~\cite{Kume:2024xvh,Dimitriou:2026agw}, whereas we leave all six parameters of \cref{eq:foreground_noise} free. This gives the template more freedom to absorb the excess of unresolved binaries, so that our estimates of the bias in the cosmological parameters are, if anything, conservative with respect to fixed-shape forecasts.

\subsection{Parameter reconstruction}\label{subsec:reconstruction}

In both cases, we reconstruct the parameters of all components simultaneously: the instrumental-noise parameters $S_a$ and $S_i$ of \cref{eq:S0_LISA}, the six parameters of the astrophysical template of \cref{eq:foreground_noise}, and the cosmological parameters $\Abg$, $f_p$, and $\rho$ of \cref{eq:CGWB} (only $\Abg$ for the flat template of \cref{eq:flat}). We use only the $A$ TDI channel.
For the models adopted here, assuming statistically independent $A$ and $E$ channels with identical PSDs, including the latter is expected to reduce the posterior widths by approximately a factor $\sqrt{2}$. If the average separation between the reference and realistic posteriors remains unchanged, the bias measures of \cref{subsec:bias_measures} would increase accordingly, suggesting that our estimates are conservative in this respect. Including the $T$ channel could further help disentangle the instrumental noise from the GW signals.

\paragraph{Likelihood.}
We compute the periodogram $D_A(f)=2\,\Delta f\,|\tilde{A}(f)|^2$ of the residual data, where $\tilde{A}(f)$ is the Fourier transform of the $A$-channel time series.
We consider all Fourier frequencies between $3\cdot10^{-5}$ and $10^{-2}$~Hz, uniformly spaced by $\Delta f=1/T_\mathrm{obs}$, with $T_\mathrm{obs}=4$~yr. This frequency range is chosen to ensure an accurate reconstruction of the instrumental-noise parameters while keeping the computational cost manageable. 
The model PSD $S_A(f;\boldsymbol{\theta})$ is the sum of the instrumental noise of \cref{eq:S0_LISA}, the astrophysical template, and the cosmological template converted to the $A$ channel. Assuming the data to be stationary and Gaussian, $D_A(f)$ follows an exponential distribution, with Whittle log-likelihood
\begin{equation}\label{eq:likelihood}
    \ln \mathcal{L}(\boldsymbol{\theta})
    =
    -
    % n_\text{seg}
    \sum_f
    \left[
        \frac{D_A(f)}{S_A(f;\boldsymbol{\theta})}
        +
        \ln S_A(f;\boldsymbol{\theta})
    \right],
\end{equation}
defined up to a constant.

We assess the Gaussian approximation underlying this likelihood by examining the distribution of the simulated data at representative frequencies. Quantile--quantile tests against a normal distribution, performed both close to the peak of the injected cosmological signal and at frequencies well separated from it, show that the distributions follow the Gaussian expectation closely over the bulk of the samples, with no appreciable difference between frequencies affected by the injection and those away from it. Deviations are confined to the extreme tails, where mild non-Gaussianity is visible in some cases. We therefore regard the assumption of Gaussian data underlying \cref{eq:likelihood} as an adequate approximation for the present analysis, rather than as an exact description of the astrophysical stochastic signal. The unresolved Galactic contribution arises from a finite population of binaries and need not be strictly Gaussian, especially in frequency regions dominated by a small number of sources. Moreover, these one-point tests do not probe correlations between frequency bins. A treatment of such non-Gaussianities and correlations is beyond the scope of this exploratory study.

\paragraph{Sampler and priors.}
We sample the posterior with the parallel-tempering ensemble sampler implemented in the \texttt{Eryn} package~\cite{Karnesis:2023ras}, using 22 walkers and 3 temperatures, for up to $10^4$ steps per walker, in the 11-dimensional parameter space of the bump template (9-dimensional for the flat template). The priors are uniform in linear or logarithmic variables, as detailed in \cref{tab:priors}. For the astrophysical parameters, the ranges are fixed, physically motivated bounds; for the instrumental-noise and cosmological parameters, they are centered on the injected values, to speed up the convergence of the sampler.

\renewcommand{\arraystretch}{1.5}
\begin{table}[!tbp]
    \centering
    \caption{Ranges for the priors in the parameter reconstruction. Barred quantities for the LISA and cosmological parameters indicate true (injected) values.}
    \label{tab:priors}
    \begin{tabular}{c c c}
        \hline
        & \textbf{parameter} & \textbf{prior} \\
        \hline
        \multirow{2}{*}{LISA}
            & $\log_{10}S_a$ & $\log_{10}\overline{S}_{a} + \left(-\tfrac{1}{2},\tfrac{1}{2}\right)$ \\
            & $\log_{10}S_i$ & $\log_{10}\overline{S}_{i} + \left(-\tfrac{1}{2},\tfrac{1}{2}\right)$ \\
        \hline
        \multirow{6}{*}{Astrophysical}
            & $\log_{10}\Afg$ & $(-42,-40)$ \\
            & $t$ & $(1,3)$ \\
            & $\alpha$ & $\left(\tfrac{1}{2},10\right)$ \\
            & $\log_{10}f_1$ & $(-3,-2.3)$ \\
            & $\log_{10}f_2$ & $(-3.5,-2)$ \\
            & $\log_{10}f_k$ & $(-5,-2)$ \\
        \hline
        \multirow{3}{*}{Cosmological}
            & $\log_{10}\Abg$ & $\log_{10}\overline{A}_{\mathrm{cos}} + (-1,1)$ \\
            & $\log_{10}f_p$ & $\log_{10}\overline{f}_{p} + (-1,1)$ \\
            & $\log_{10}\rho$ & $\log_{10}\overline{\rho} + (-1,1)$ \\
        \hline
    \end{tabular}
\end{table}

For efficiency, the walkers are initialized from a Gaussian centered on the injected parameter vector, for the instrumental and cosmological parameters, and on the prior mean for the astrophysical template, with a standard deviation equal to 1\% of each parameter's prior width.
We verified that the chains are converged by monitoring the integrated autocorrelation time, and that, for a subset of injections, initializing the walkers from the prior yields the same posteriors.
Note that starting with wider priors is not expected to change the result, as no multimodality or other issues have been found in previous similar studies~\cite{Caprini:2019pxz,Flauger:2020qyi}. Since the same priors are used in both cases, they cannot by themselves produce a difference between the two posteriors. 
The code used to generate the data and run the parameter reconstruction is available in the Git repository~\cite{git_LISA_ForeBackground}.

\subsection{Measures of bias}\label{subsec:bias_measures}

We compare the marginalized posteriors of the realistic and reference cases through the means and standard deviations of the posterior samples returned by \texttt{Eryn}.
For each parameter $\theta$, we denote by $\mu_\theta^\mathrm{real}$ and $\sigma_\theta^\mathrm{real}$ ($\mu_\theta^\mathrm{ref}$ and $\sigma_\theta^\mathrm{ref}$) the mean and standard deviation of its posterior in the realistic (reference) case (see \cref{tab:priors}).
% , computed in the variable in which $\theta$ is sampled, i.e.\ $\log_{10}\theta$ for the cosmological parameters (see \cref{tab:priors}). 
We measure the shift of each parameter, normalized to the typical width of the two posteriors, by
\begin{equation}\label{eq:distance_vector}
    \dist_\theta \equiv \frac{\mu_\theta^\mathrm{real}-\mu_\theta^\mathrm{ref}}
    {\sqrt{\left[\left(\sigma_\theta^\mathrm{real}\right)^2+\left(\sigma_\theta^\mathrm{ref}\right)^2\right]/2}}\, .
\end{equation}
As an overall measure of the bias in the cosmological parameters, we combine these shifts into the \emph{standardized mean difference}\footnote{$\dist_\mathrm{cos}$ coincides with the Mahalanobis distance, $\dist^2_\text{Mb}\equiv (\mu_1-\mu_2)^T\Sigma^{-1}(\mu_1-\mu_2)$, between the two posterior means, if the correlations between parameters are neglected and the covariance $\Sigma$ is replaced by the average of the two posterior covariances. 
A comparison of the results obtained using different distance measures is presented in \cref{fig:distance_comparison} in the Appendix.}
\begin{equation}\label{eq:distance}
    \dist_\mathrm{cos} \equiv \sqrt{\sum_{\theta\in\Theta_\mathrm{cos}} \dist_\theta^2}\, ,
\end{equation}
where $\Theta_\mathrm{cos}=\{\log_{10}\Abg,\log_{10}f_p,\log_{10}\rho\}$ for the bump template and $\Theta_\mathrm{cos}=\{\log_{10}\Abg\}$ for the flat one. Since the bias can also be transferred to the astrophysical template, as happens for the flat injections (\cref{subsec:flat_injection}), we define analogously
%$\dist_\mathrm{ast}$, 
\begin{equation}\label{eq:distance_ast}
    \dist_\mathrm{ast} \equiv \sqrt{\sum_{\theta\in\Theta_\mathrm{ast}} \dist_\theta^2}\, ,
\end{equation}
where $\Theta_\mathrm{ast}=\{\log_{10}\Afg,t, \alpha, \log_{10}f_1, \log_{10}f_2, \log_{10}f_k \}$.
%with the sum running over the six parameters of \cref{eq:foreground_noise}.
Note that, while the standardized mean difference \cref{eq:distance_vector} is computed on the parameters of \cref{tab:priors}, defined in either linear or logarithmic scale, for $\sigma_\theta\ll\mu_\theta$ we have $\mathcal{D}_{log_{10}\theta}\approx \mathcal{D}_{\theta}$.

The posteriors of loud signals are very narrow, so a large $\dist_\theta$ may correspond to a small shift in absolute terms.
Finally, means and standard deviations do not fully characterize non-Gaussian or multi-modal posteriors. In \cref{app:JS}, we verify that the Jensen-Shannon divergence, which compares the full distributions, identifies the same region of maximal bias.

\section{Results and analysis}\label{sec:results}
\subsection{Log-normal bump injection}\label{subsec:bump_injection}
\begin{figure}[!tbp]
    \centering

    \includegraphics[width=\linewidth]{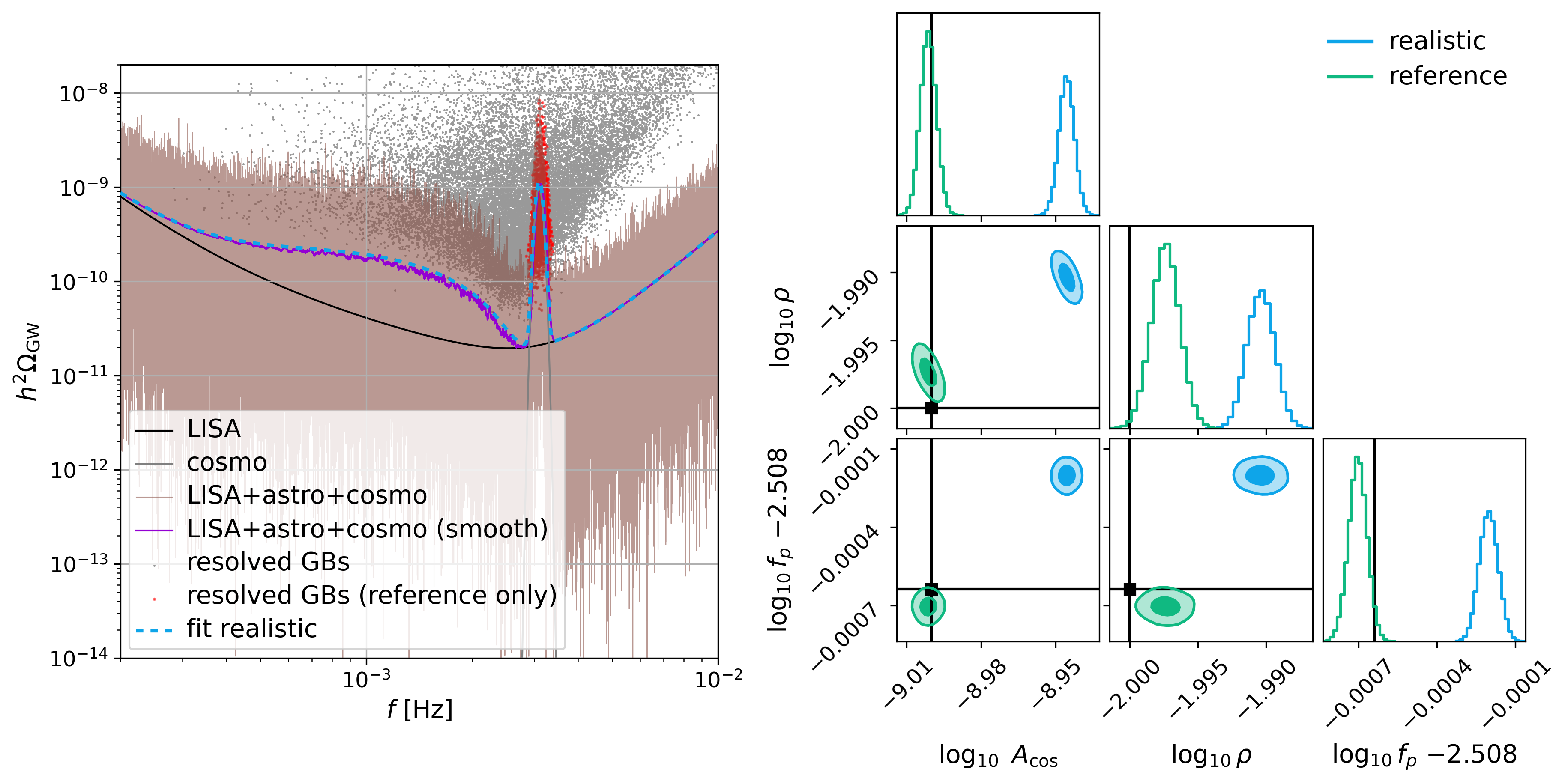}

    \includegraphics[width=\linewidth]{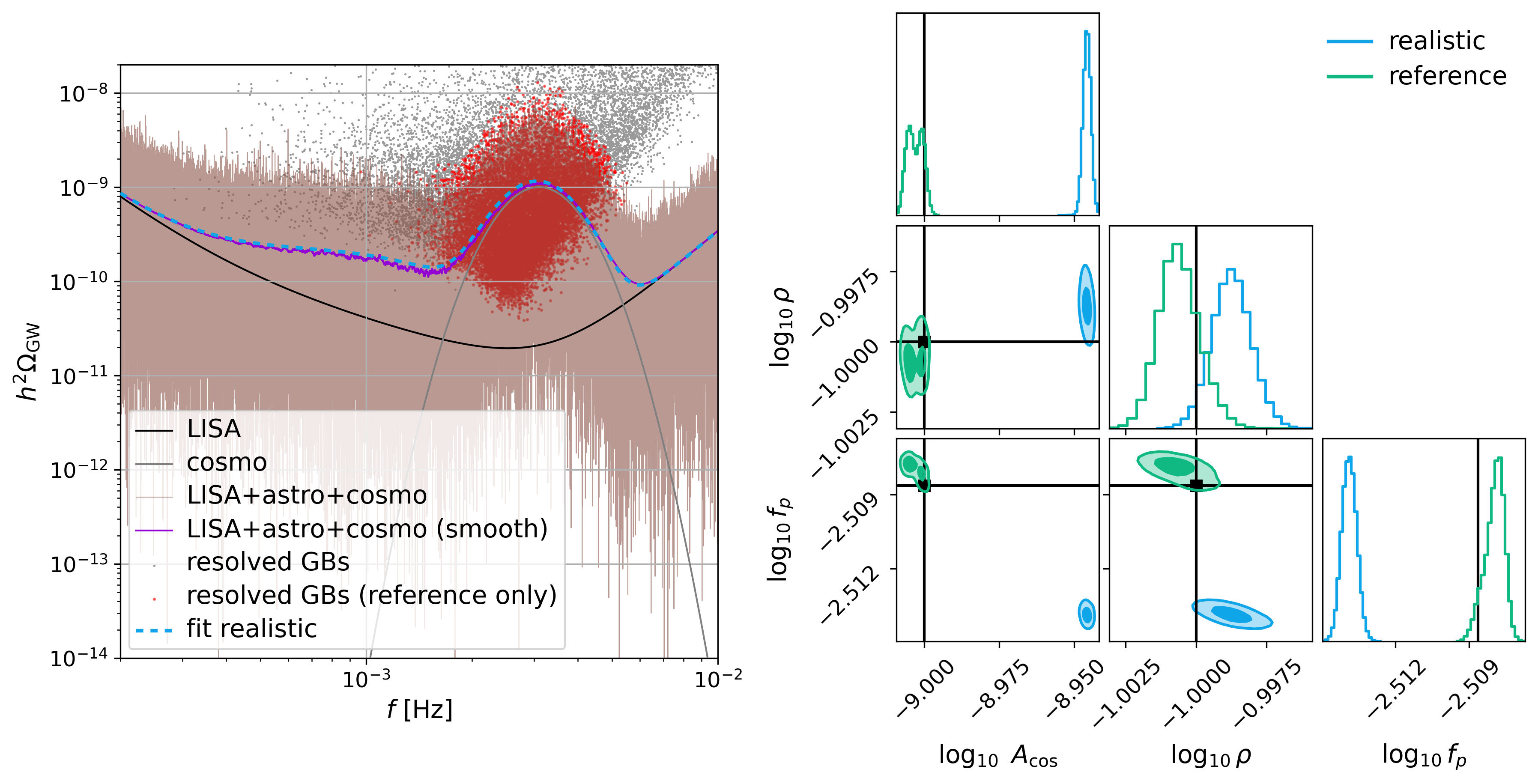}

    \caption{
        Corner plots of the posterior distributions for a representative cosmological injection with $f_p=3.1$~mHz, $\Abg=5\cdot10^{-10}$, and $\rho=10^{-2}$ ($10^{-1}$) for the top (bottom) panels. Left panels show the corresponding total signal, including the instrumental noise, the residual astrophysical stochastic signal, and the cosmological stochastic signal.
        The posterior for the realistic case is shown in blue, and the one for the reference case, obtained by adding the cosmological signal after the \iterativesubtraction, is in emerald. Solid black lines mark the true cosmological parameter values.
        }
    \label{fig:noise_posterior}
\end{figure}

The posterior distributions reveal statistically significant biases in
the reconstruction of the cosmological parameters $\Abg$, $\rho$ and
$f_p$ for several of the injections considered.
For the representative narrow injection shown in
\cref{fig:noise_posterior} (top panels), the relative shifts in the
posterior means amount to $\delta_{\Abg}\approx13\%$,
$\delta_\rho\approx1.6\%$, and $\delta_{f_p}\approx0.11\%$,
where $\delta_\theta\equiv\mu_\theta^\text{real}/\mu_\theta^\text{ref}-1$.
Despite their modest fractional magnitudes, these shifts correspond
to several standard deviations of the respective posterior distributions.

Notably, the reconstruction identifies the cosmological signal even when its amplitude is smaller than that of the astrophysical stochastic signal---as observed for injections with $\Abg=5\cdot10^{-11}$.
For the specific injection with $f_p=2$~mHz, $\Abg = 5\cdot10^{-11}$, the bias is smaller in magnitude but remains present and statistically significant.

\begin{figure}
    \centering
    \includegraphics[width=\linewidth]{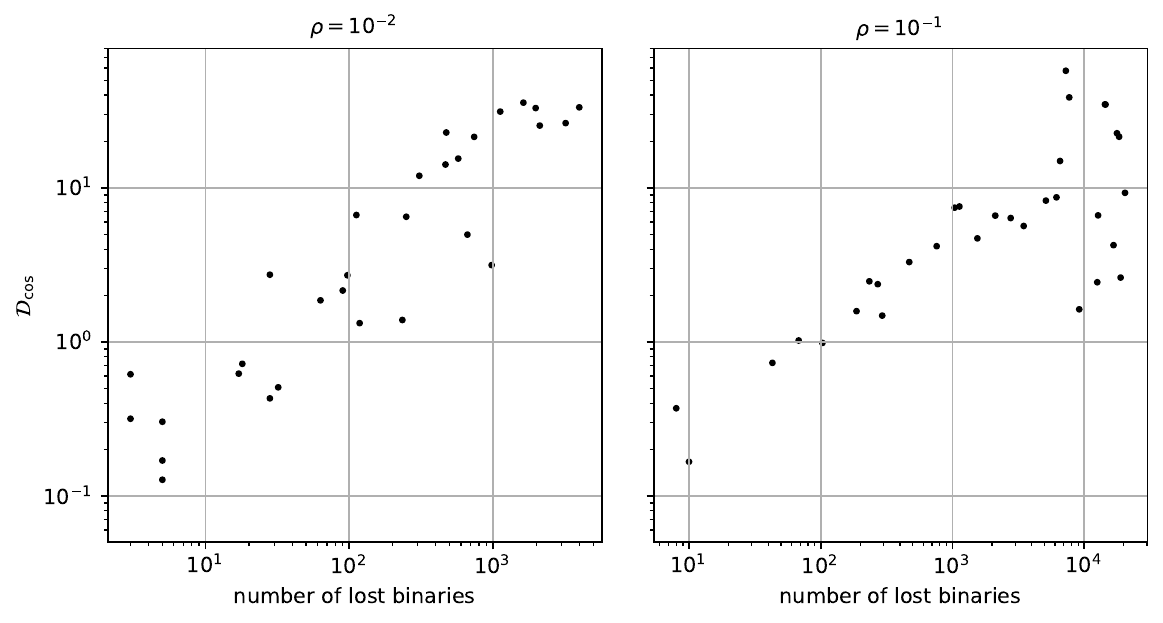}
    \caption{Comparison between $\dist_\text{cos}$---the distance between the \emph{realistic} and \emph{reference} posterior distributions measured by \cref{eq:distance}---and the number of binaries rendered unresolvable by the cosmological signal.
    }
    \label{fig:bias_vs_count}
\end{figure}

\begin{figure}[!tbp]
    \centering
    \includegraphics[width=\linewidth]{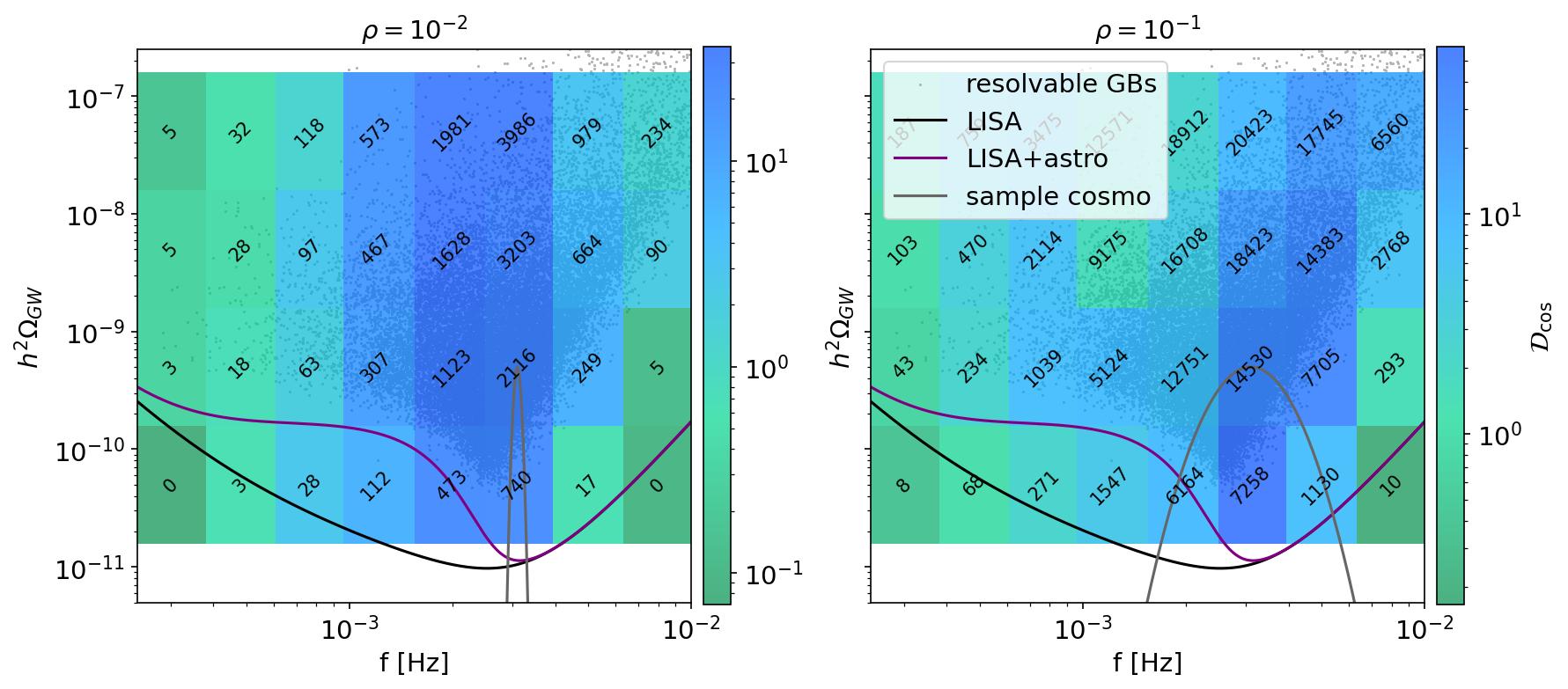}
    \caption{Distribution of posterior distances for injections with $\rho=10^{-2}$ (left) and $\rho=10^{-1}$ (right).
    Color represents the standardized mean difference defined in \cref{eq:distance}.
    Numbers within each bin indicate the count of GBs that become unresolvable in the presence of the cosmological signal.
    The gray curves indicate a representative injection at $f_p=3.1$~mHz, $\Abg=5\cdot10^{-10}$.
    All other injections correspond to shifts of this curve such that its peak is located at the center of the corresponding bin.
    }
    \label{fig:distance_distr}
\end{figure}

To make the connection between the reconstruction bias and the change in source resolvability explicit, \cref{fig:bias_vs_count} shows $\dist_\mathrm{cos}$ as a function of the number of binaries rendered unresolvable by the cosmological signal, as reported in the bins of \cref{fig:distance_distr}.
The latter reports the posterior distances $\dist_\mathrm{cos}$ defined in \cref{eq:distance} for the injections with $\rho=10^{-2}$ (left panel) and $\rho=10^{-1}$ (right panel), as a function of their peak frequency and amplitude.
A clear positive trend emerges, with larger losses in binary resolvability generally associated with more pronounced biases in the reconstruction of the cosmological parameters.
Consistently, the largest values of $\dist_\mathrm{cos}$ occur for injections with peak frequencies between approximately 2 and 3~mHz, where the loss of resolvable binaries is most pronounced.

In contrast to the cosmological parameters, the parameters of the astrophysical template of \cref{eq:foreground_noise} exhibit no significant bias between the \emph{reference} and \emph{realistic} cases, with $\dist_\mathrm{ast} \lesssim 1$ in all our $\rho=10^{-2}$ and $\rho=10^{-1}$ injections.  See \cref{app:full_posteriors} for details.

\begin{figure}[!tbp]
    \centering
    \includegraphics[width=\linewidth]{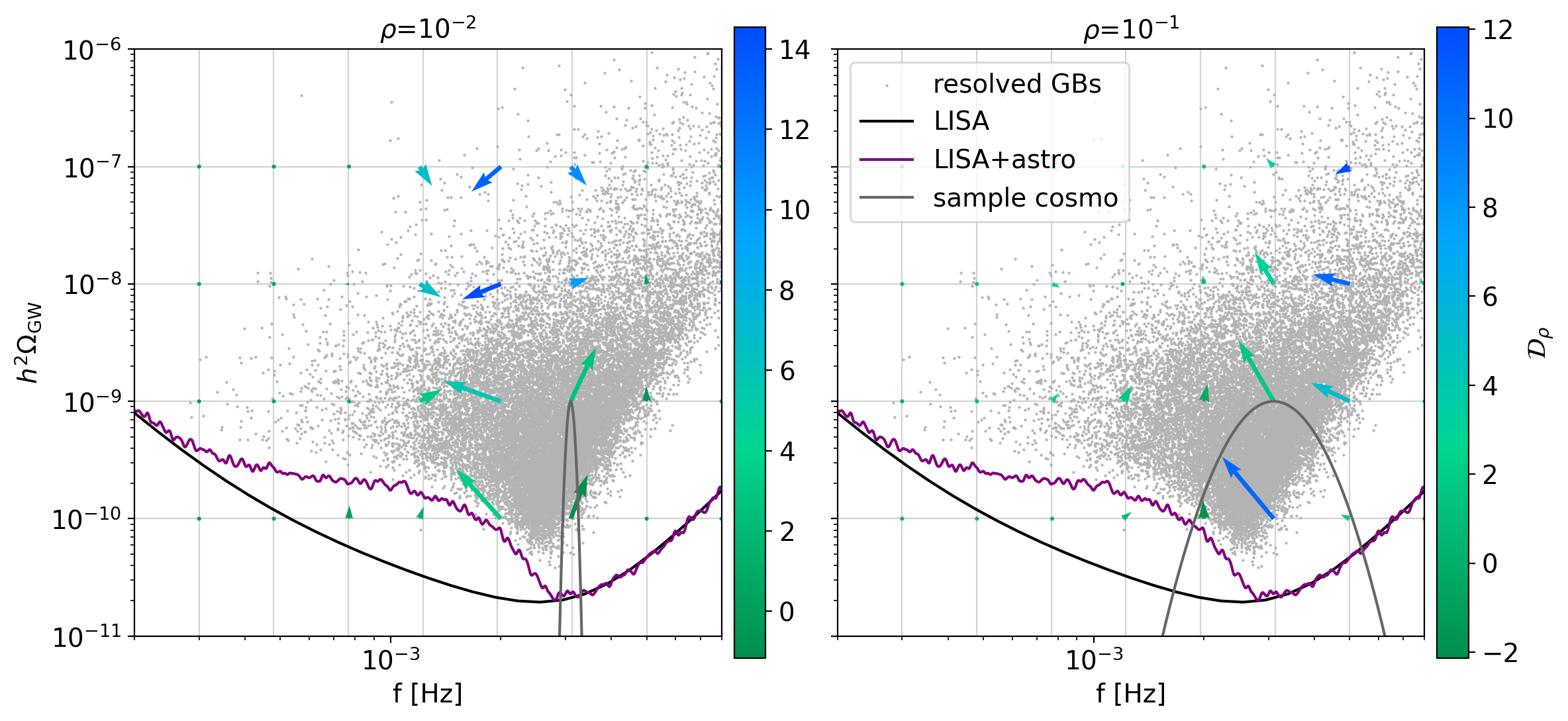}
    \caption{Distribution of the vector biases $\dist_{\log_{10}f_p},\, \dist_{\log_{10}\Abg},\, \dist_{\log_{10}\rho}$.
    Each grid point represents an injection, with width parameter $\rho=10^{-2}$ and $10^{-1}$ for the left and right panels, respectively. The arrows originate at the injected values of the peak frequency and amplitude, their displacements along the two axes represent the corresponding biases ($\dist_{\log_{10}f_p},\dist_{\log_{10}\Abg}$), and color indicates the bias in $\rho$, the reconstructed width. The arrows' magnitudes are scaled by a factor of 100 (left) and 200 (right) for visibility.
    The gray curves indicate a representative cosmological signal at $f_p=3.1$~mHz, $\Abg=5\cdot10^{-10}$.
    }
    \label{fig:vectorBias}
\end{figure}

\Cref{fig:vectorBias} displays the distribution of $\dist_\theta$ of \cref{eq:distance_vector} across all injections. For each injection, a vector is drawn at the injected GW peak, whose direction represents the bias in the $(f_p, \Abg)$ plane, while the color scale encodes the associated bias in $\rho$. For visual clarity, the vector magnitudes are scaled by a factor of 100 (left panel) and 200 (right panel), respectively.

For the injections with $\rho=10^{-2}$, we may give a qualitative interpretation of the direction of these biases as follows. The excess of unresolved binaries increases the residual stochastic floor in the frequency range of the injected cosmological signal, which we might naively expect to always produce a positive bias in the reconstructed cosmological amplitude, $\dist_{\log_{10}\Abg}>0$. However, this additional contribution also extends over a broader frequency range, effectively ``smearing out'' the reconstructed cosmological signal. Consequently, the fit tends to overestimate the cosmological width, $\dist_{\log_{10}\rho}>0$, wherever the bias is statistically significant. For stronger injections, $\Abg\gtrsim 5\cdot10^{-10}$, this broadening appears to dominate the reconstruction, favoring a wider but lower peak and thus producing a negative amplitude bias, $\dist_{\log_{10}\Abg}<0$.

\subsection{Flat injection}\label{subsec:flat_injection}
For the flat template of \cref{eq:flat}, we follow the same procedure, illustrated in \cref{fig:scheme}, and compare the posteriors for the nine injections described in \cref{subsec:CGWB}. As in the previous case, we also reconstruct the parameters of the astrophysical template of \cref{eq:foreground_noise} and of the LISA instrumental noise of \cref{eq:S0_LISA}.

For the reference case, in which the signal is injected only after the \iterativesubtraction, the cosmological amplitude is reconstructed to within approximately one standard deviation only for $3\cdot10^{-11}\lesssim\Abg\lesssim2\cdot10^{-10}$. We do not find a significant bias, relative to the injected value, in the reconstructed cosmological amplitude when the signal is injected before the \iterativesubtraction, i.e., in the realistic case. This behavior is expected, given the broad frequency span of the signal: the excess is confined to the knee region, so that it resembles an extension of the astrophysical stochastic signal to higher frequencies rather than a flat cosmological signal. The astrophysical template can absorb it, while the cosmological amplitude remains constrained by the frequencies where the excess is negligible. Accordingly, the distance between the reconstructed amplitudes in the reference and realistic cases is small compared to those obtained for the log-normal bump injection, discussed in \cref{subsec:bump_injection}. Its values are reported in the last column of \cref{tab:ast_bias_flat}.

\begin{table*}[t]
    \centering
    \small
    \setlength{\tabcolsep}{6pt}
    \caption{Individual distances of the astrophysical parameters
    for flat cosmological injections of various amplitudes $\Abg$.
    The last two columns report the combined astrophysical and
    cosmological distances, $\dist_\mathrm{ast}$ and
    $\dist_\mathrm{cos}$, respectively.
    }
    \begin{filecontents*}{vectorDistances.csv}
A,dSa,dSi,dAast,dt,dalpha,df1,df2,dfk,dA,D_LISA,D_ast,D_cos
1.25e-11,-0.15877303274045412,-0.45590782115136447,-0.32971829736762337,-0.8972572581419935,-2.8087981385825023,12.127587200276372,1.8624088799704628,-0.4415044649273905,0.9242574254290358,0.48276372824870123,12.631112225582628,0.9242574254290358
2e-11,-0.5868413898666465,-1.3472574045146435,0.2564518369561697,-1.06347275158575,-2.464424811035574,9.589557065191434,3.007857423665658,-0.9585615096018416,2.6733388471029316,1.4695187412483555,10.449678590399085,2.6733388471029316
3.15e-11,-1.2855598740965302,-1.639563187591724,-0.9330734744913337,-2.6335914974792676,-3.5502933060604285,18.073979498908642,7.655258530946696,-0.4474099401288811,2.8617380129071925,2.0834662550646272,20.14653584615926,2.8617380129071925
5e-11,-0.84762949946983,-0.5285501564883521,-0.8893226955893659,-2.179110414220778,-2.5133065392096756,7.5628277437915505,3.022493456573256,-0.608189270354441,1.1516685137321074,0.9989199348773334,8.863286703032657,1.1516685137321074
8e-11,-1.0703003611720612,-0.71765007458785,-1.7942927552233687,-3.664924893240763,-1.8474584958751923,11.942205342631219,9.723830761157235,-0.45909539031658736,1.0133406810874066,1.2886289196975953,16.045067327784313,1.0133406810874066
1.25e-10,-1.1273611315770278,-0.026297220691850386,-1.3423445829323255,-3.4387785220126688,-1.465727857638138,14.95656716496686,10.401607898563698,-0.5352658504301848,0.2597191692070051,1.1276677989579877,18.653533247663944,0.2597191692070051
2e-10,-0.6254477205048576,-1.113841380282076,-0.9665252813446317,-1.690008151905412,-0.9359471869900524,3.7908405061277373,2.6625996138642054,-0.3122980144042233,1.3011262325875927,1.27743002607321,5.1209114722155755,1.3011262325875927
3.15e-10,-0.49783193267360226,-1.8970904590219237,-0.21502536532971464,-0.7237300355131329,0.19520011944323387,3.8591117338946437,1.755172986767552,-0.40680148488969714,1.8580780567919741,1.9613232377406706,4.329779116183641,1.8580780567919741
5e-10,-0.3591553853569881,2.2238170908615538,0.24136573859361146,-1.8820390336622415,-4.434762532880688,-1.4351679874894703,4.581424428263708,0.20377109901167767,-2.196939201122235,2.252632913823038,6.8086802445140515,2.196939201122235
\end{filecontents*}
\pgfplotstabletypeset[
        col sep=comma,
        columns={
            A,
            dAast,
            dt,
            dalpha,
            df1,
            df2,
            dfk,
            D_ast,
            D_cos
        },
        column type=c,
        fixed,
        fixed zerofill,
        precision=2,
        columns/A/.style={
            column name={$\Abg$},
            column type={c|},
            sci,
            sci zerofill,
            precision=2
        },
        columns/dAast/.style={
            column name={$\dist_{\log_{10}\Afg}$}
        },
        columns/dt/.style={
            column name={\ensuremath{\dist_t}}
        },
        columns/dalpha/.style={
            column name={\ensuremath{\dist_\alpha}}
        },
        columns/df1/.style={
            column name={\ensuremath{\dist_{\log_{10}f_1}}}
        },
        columns/df2/.style={
            column name={\ensuremath{\dist_{\log_{10}f_2}}}
        },
        columns/dfk/.style={
            column name={\ensuremath{\dist_{\log_{10}f_k}}},
            column type={c|}
        },
        columns/D_ast/.style={
            column name={\ensuremath{\dist_\mathrm{ast}}},
            column type={c!{\hspace{1em}}}
        },
        columns/D_cos/.style={
            column name={\ensuremath{\dist_\mathrm{cos}}}
        },
        every head row/.style={
            before row=\toprule,
            after row=\midrule
        },
        every last row/.style={
            after row=\bottomrule
        }
    ]{vectorDistances.csv}
    \label{tab:ast_bias_flat}
\end{table*}

In contrast, we observe substantial biases in the two roll-off frequencies $f_{1,2}$, which are generally overestimated in the realistic case. The amplitude $A_{\rm ast}$ and tilt $t$ of the astrophysical template tend instead to be underestimated, with the largest shifts occurring at intermediate cosmological amplitudes $\Abg\approx10^{-10}$.
\Cref{tab:ast_bias_flat} shows the values of $\dist_\theta$ for each injection and each astrophysical parameter, and the overall distance $\dist_\mathrm{ast}$.

Plots of the spectra and posterior distributions for a representative injection with $\Abg=1.25\cdot10^{-10}$ are shown in \cref{fig:posterior_full_flat}. Additional plots and data are available in the Git repository \cite{git_LISA_ForeBackground}.
Hence, even when the reconstructed cosmological amplitude is unbiased, the reconstructed astrophysical stochastic signal differs from the one obtained when the Galactic population is considered in isolation: the bias is transferred from the cosmological to the astrophysical component.
This transfer is not harmless. First, the effective parameters of the astrophysical template are the input of any inference on the Galactic population based on its stochastic signal, to which their bias propagates. Second, the cosmological amplitude is protected only because the template has enough freedom to absorb the excess, here through an upward shift of the roll-off frequencies $f_{1,2}$. In forecasts that fix the shape of the astrophysical template and vary only its amplitude (see \cref{subsec:standard}), the same excess cannot be absorbed, and we expect it to bias the cosmological amplitude.

\section{Discussion}\label{sec:discussion}

We have shown that the standard assumption that different stochastic components can be modeled by independent templates is not generally valid. The astrophysical templates used in current component-separation studies are derived from a single population plus instrumental noise; once other stochastic components are present, they no longer describe the residual of that population.
In particular, the presence of an additional cosmological component modifies the resolvability of Galactic binaries.
The resulting astrophysical stochastic signal therefore differs from that predicted when the Galactic population is modeled in isolation, leading to biases in the inferred parameters of the different components.
For some of the benchmarks considered here, the bias in the reconstruction of the cosmological parameters substantially exceeds the corresponding statistical uncertainties.
The largest deviations are observed when the injected cosmological signal lies near the roll-off frequency of the astrophysical stochastic signal, at 2-3\,mHz.
%$f\approx 3$~mHz.
This frequency band hosts a large population of GBs close to the resolvability threshold, making the astrophysical stochastic signal particularly sensitive to the presence of an additional stochastic component.

The aim of this work is to highlight the problem of inter-template dependencies and quantify their impact on parameter inference.
While we do not attempt to provide a complete solution, several possible mitigation strategies can be considered.
For cosmological signals localized in frequency, such as the narrow injection shown in \cref{fig:noise_posterior}, one possibility would be to estimate the underlying GB population within the affected frequency interval by interpolating the resolved population in neighboring frequency bands. The corresponding contribution from binaries rendered unresolvable by the cosmological signal could then be estimated and accounted for in the astrophysical stochastic signal.
However, this approach will break down at higher frequencies, where the density of resolved GBs becomes too low for the underlying population to be reliably estimated by interpolation.

A more general option is a self-consistent model of the astrophysical stochastic signal. Rather than adopting a template derived in the absence of other stochastic components, the astrophysical stochastic signal could be computed from a population model, by assessing source resolvability against the full model PSD, including the instrumental noise and the cosmological signal. The population hyperparameters could in turn be constrained by the catalog of resolved binaries delivered by the global fit (see Refs.~\cite{Toubiana:2026yml,Criswell:2026xqk} for population inference within the global fit, and Ref.~\cite{Jiang:2026zto} for an estimate of the Galactic stochastic signal based on the resolved binaries), in line with the conclusion that information from the resolved sources is needed for an unbiased separation. Such an approach would require a fast emulator of the astrophysical stochastic signal as a function of the population and noise parameters.

Our results also indicate that, for the class of templates considered here, the induced bias varies smoothly across the cosmological-parameter space. This raises the possibility of constructing a mapping between the injected and reconstructed parameters by sampling the parameter space on a sufficiently dense grid, as illustrated in \cref{sec:results}. If this mapping is sufficiently smooth and locally invertible, and retains its validity under changes in the GB population, instrumental noise, and cosmological model, it could in principle be used to correct the inferred cosmological parameters.

We have also neglected the annual modulation of the astrophysical stochastic signal produced by LISA's orbital motion. Because the astrophysical stochastic signal is anisotropic, whereas the cosmological one is expected to be isotropic, their different time dependence provides additional information that may aid their separation \cite{Seto:2004ji,Adams:2013qma,Boileau:2021sni,Digman:2022jmp,Hindmarsh:2024ttn,Criswell:2025acn}.
Annual modulation could therefore reduce the degeneracy considered here. It does not, however, necessarily remove the underlying effect: an additional stochastic signal can still alter which Galactic binaries are resolved throughout the modulation cycle, thereby modifying the time-dependent astrophysical stochastic signal.

More general instrumental-noise models allow for frequency-dependent uncertainty in the noise PSDs and cross-spectral densities. Such uncertainties can degrade the reconstruction of stochastic signals: for the log-normal bump of \cref{eq:CGWB}, Ref.~\cite{Muratore:2023gxh} finds an increase in parameter uncertainties by a factor of $\sim2$--$8$. For the stronger signals considered here, however, the bias induced by the excess unresolved GB component can exceed $10\sigma$, and is therefore expected to remain significant even in the presence of instrumental-noise uncertainty.
Unequal and time-dependent arm lengths provide a further correction to the idealized noise model. Their impact is particularly pronounced in the $T$ channel at frequencies below approximately $10$~mHz~\cite{Wang:2020fwa}. Since our analysis uses the $A$ channel, with $E$ providing approximately equivalent sensitivity, we neglect these sub-dominant corrections here.

We have also restricted the analysis to a single realization of the GB population. Our aim is not to characterize the population-to-population variance of the astrophysical stochastic signal, but to isolate the systematic change in binary resolvability induced by an additional stochastic component. Quantifying the astrophysical variance of the effect would require marginalizing over multiple population realizations. Nevertheless, given the magnitude of the biases in some cases, we do not expect the qualitative conclusions to change.

Two further remarks follow from \cref{eq:snr_window}. First, nothing in it is specific to Galactic binaries or to cosmological signals: it applies to any population with sources close to the resolvability threshold and to any additional stochastic component, including the stochastic signal of extragalactic binaries. The templates of the astrophysical stochastic signals are thus interdependent among themselves as well: the joint numerical computation of Ref.~\cite{Perego:2025bif} accounts for this interdependence, which is however not yet encoded in the templates. Second, the effect leaves a signature in the catalog of resolved sources: a stochastic component localized in frequency produces a deficit of resolved binaries in its band, with respect to the neighboring ones. This deficit is observable in principle, and could serve as a consistency check of the component separation.

Our findings also clarify which part of the problem can be solved by improved templates. For known astrophysical populations, a multi-population analysis, in which the resolvability of the sources of each population is assessed against the whole astrophysical stochastic floor, may make it feasible to determine an overall astrophysical template, along the lines of the numerical computation of Ref.~\cite{Perego:2025bif}. Achieving the same in the presence of a cosmological stochastic signal is instead computationally prohibitive, owing to the huge variety of possible cosmological signals and to the unknown properties of any such signal: the astrophysical template would have to be recomputed for every cosmological spectrum considered in the reconstruction.

All these are interesting directions, but they require substantial dedicated work, and we leave them for future studies. Such studies are, however, rather urgent. A realistic assessment of the capabilities of LISA affects the planning of the mission itself: figures of merit ensure that the specifications of the LISA components under construction are compatible with the mission goals, and the accuracy with which these goals can be reached plays an important role. Moreover, the theoretical uncertainties on the signal waveforms, in particular those of cosmological signals, should ideally lie below the reconstruction accuracy of LISA. Achieving this requires a research program across the broad community working on these signals, and the estimates of the reconstruction accuracy should therefore not overlook subtleties that lead to biases.    

Ultimately, a reliable separation of the different contributions may require a joint treatment of resolvable populations, astrophysical stochastic signals, instrumental noise, and possible cosmological stochastic signals, as envisaged by global fit analyses.
Our results show that treating these components independently can introduce significant systematic effects even when each individual template accurately describes the corresponding component in isolation.
A consistent global analysis may therefore be important not only for parameter estimation, but also for robustly assessing the detectability and properties of cosmological stochastic signals in future LISA observations, as well as for controlling possible leakage between the stochastic components and the resolvable sources.

\section*{Acknowledgments}
We are grateful to Stanislav Babak and Riccardo Buscicchio for useful discussions.
We acknowledge the efforts of the LDC group in developing and making publicly available the dataset used in this study.
M.F. is supported by LIP, by the
Portuguese Foundation for Science and Technology (FCT), reference LA/P/0016/2020, and from ERC-PT A-Projects ``Unveiling'', financed by PRR, NextGenerationEU.
M.F. is directly funded by FCT under the grant no.\ PRT/BD/154730/2023 (\url{https://doi.org/10.54499/PRT/BD/154730/2023}).
M.F. is grateful to the Department of Mathematics and Physics at the University of Stavanger for its hospitality throughout the development of this work and for its financial support of academic activities. N.~K.\ was supported by the Hellenic Foundation for Research and Innovation (H.F.R.I.) under the 4th Call for HFRI Research Projects to support Post-doctoral Researchers (Project Number 28418).

\appendix
\crefalias{section}{appendix}
\section{Alternative distance measures}\label{app:JS}

To check that the results of \cref{sec:results} do not depend on the specific choice of the distance $\dist_\mathrm{cos}$ in \cref{eq:distance}, we also compare the realistic and reference posteriors using the Jensen-Shannon (JS) divergence. The JS divergence is a common measure of the distance between distributions, which is defined as a symmetrized version of the Kullback-Leibler (KL) divergence:
\begin{align}
    \dist_\mathrm{KL}(p,q) &\equiv \int_{-\infty}^\infty dx\ p(x) \log\frac{p(x)}{q(x)} \;,\\
    \dist_\mathrm{JS}(p,q) &= \frac{1}{2}\left[
    \dist_\mathrm{KL}(p,(p+q)/2) +
    \dist_\mathrm{KL}(q,(p+q)/2)
    \right] \;.
\end{align}
Using the base-2 logarithm in the expression above normalizes the JS divergence to
\begin{equation}
    0\le \dist_\mathrm{JS} \le 1\ ,
\end{equation}
where the lower and upper bounds correspond to identical and completely disjoint distributions, respectively.

\begin{figure}[!tbp]
    \centering
    \includegraphics[width=\linewidth]{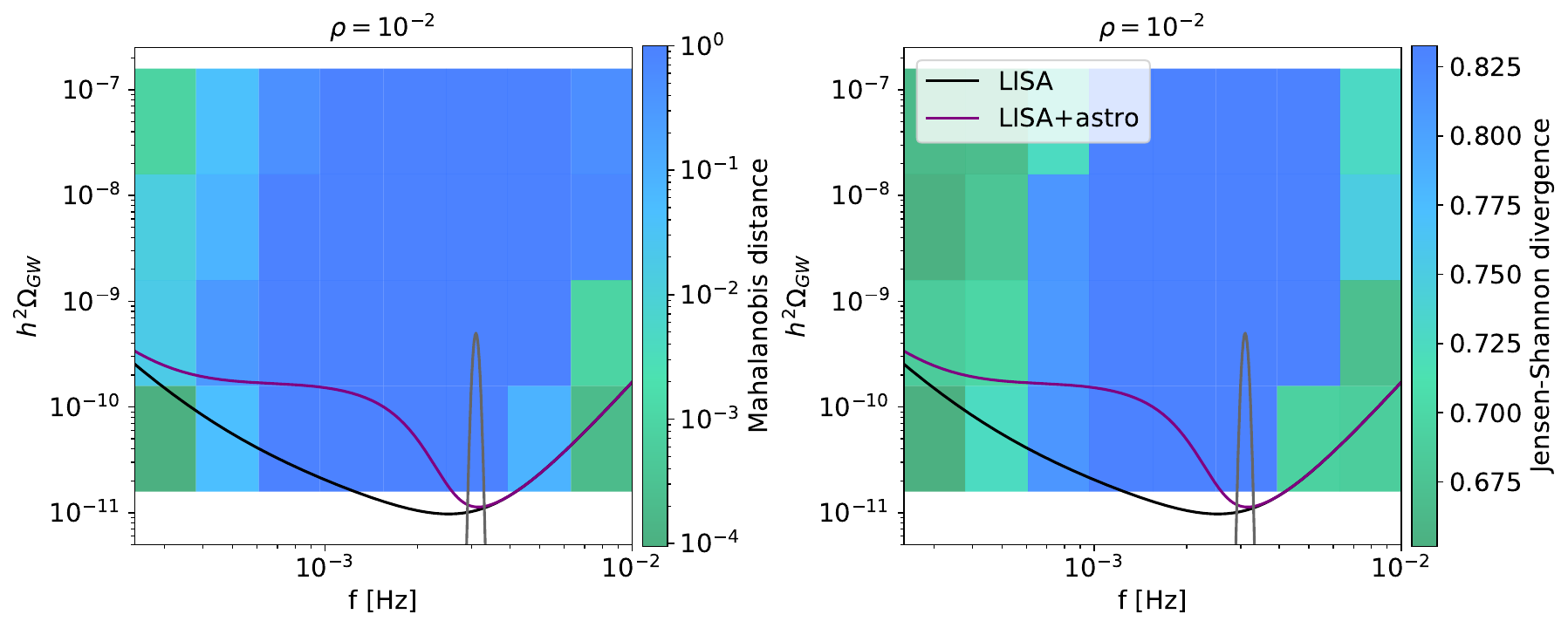}
    \caption{Comparison between the Jensen-Shannon and Mahalanobis distances, for the injections at $\rho=10^{-2}$.}
    \label{fig:distance_comparison}
\end{figure}

\Cref{fig:distance_comparison} compares the distributions of JS and Mahalanobis distances for the set of injections at $\rho=10^{-2}$, to be compared with the left panel of \cref{fig:distance_distr}.
Both measures identify the same region of maximal bias, around $f\sim1$--$3$~mHz, confirming that our conclusions do not depend on the choice of distance measure.

\section{Full posteriors}\label{app:full_posteriors}
\begin{figure}[!tbp]
    \centering
    \includegraphics[width=\linewidth]{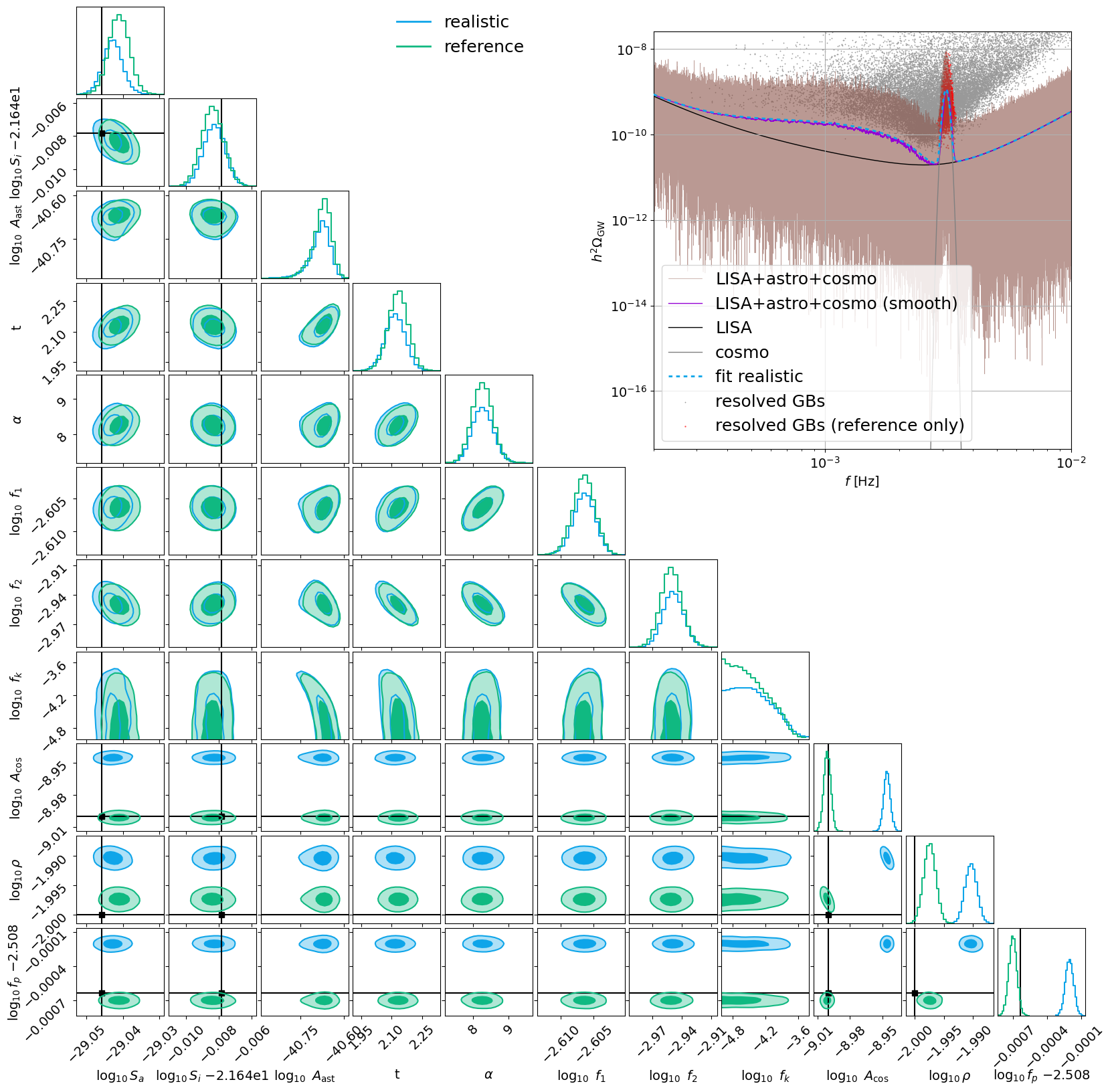}
    \caption{Full posteriors, including cosmological, astrophysical, and LISA parameters, for a \emph{narrow} injection, with cosmological parameters $f_p=3.1$~mHz, $\Abg=5\cdot10^{-10}$, $\rho=10^{-2}$.
    Emerald corresponds to the reconstruction for the \emph{reference} case, while blue corresponds to the (biased) reconstruction for the \emph{realistic} scenario.
    The upper right panel displays the stochastic data on which we run the inference, including the population of resolvable GBs and the best fit for the realistic scenario. The best fit for the reference case is virtually indistinguishable and  therefore not included in the plot.
    }
    \label{fig:posterior_full_narrow}
\end{figure}

\begin{figure}[!tbp]
    \centering
    \includegraphics[width=\linewidth]{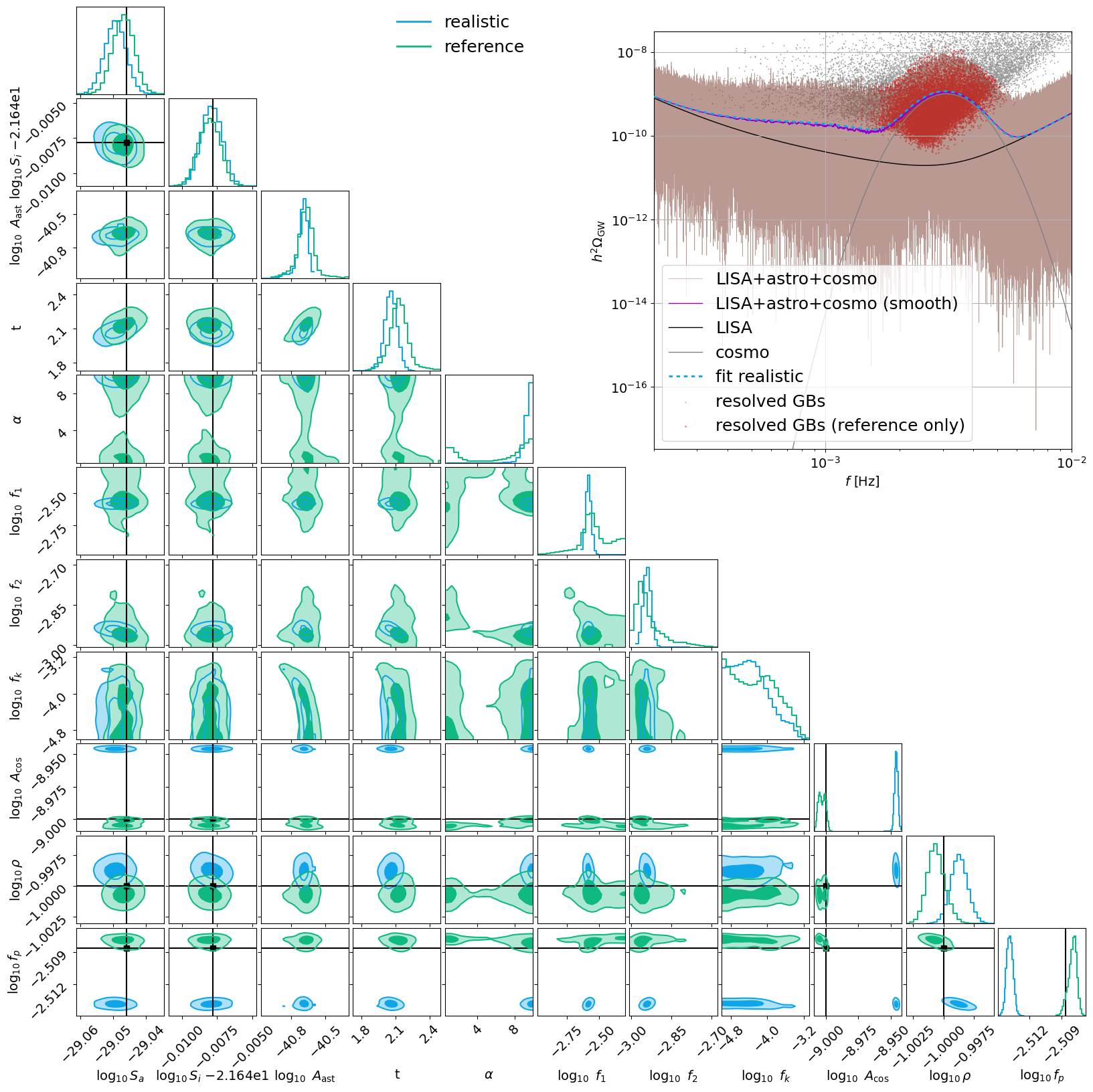}
    \caption{Full posteriors, including cosmological, astrophysical, and LISA parameters, for a \emph{wide} injection, with cosmological parameters $f_p=3.1$~mHz, $\Abg=5\cdot10^{-10}$, $\rho=10^{-1}$.}
    \label{fig:posterior_full_wide}
\end{figure}

We include full posterior distributions, including the LISA noise and astrophysical parameters for the representative injections in \cref{fig:posterior_full_narrow,fig:posterior_full_wide}, with $f_p=3.1$~mHz, $\Abg=5\cdot10^{-10}$, and $\rho=10^{-2}$ and $10^{-1}$, respectively.
We observe no significant discrepancies in the reconstruction of both LISA and astrophysical parameters. In particular, the posterior distribution of the LISA parameters $S_a,S_i$ is consistent with their true values. 
No true values can be defined for the parameters of the astrophysical template of \cref{eq:foreground_noise}. We notice instead a significant degeneracy between the tilt $t$ and the knee frequency $\log_{10}{f_k}$ parameters.

We note that, for the \emph{narrow} injection, both reconstructions favor a region of the parameter space of $S_\mathrm{ast}(f)$ different from that reported in Ref.~\cite{Karnesis:2021tsh} and illustrated in \cref{fig:templates}.
In particular, the inferred knee frequency $f_k$ is considerably lower and strongly degenerate with the amplitude $\Afg$, while the roll-off frequency $f_1$ effectively takes over the role of the knee frequency. The inferred tilt, $t\simeq2.15$, also exceeds the expected value of $5/3$.
We attribute this behavior to the flexibility and intrinsic parameter degeneracies of the phenomenological template, rather than to a physically meaningful change in the astrophysical stochastic signal.
Importantly, this feature is common to both reconstructions and is therefore not indicative of the systematic bias investigated in this work.

\begin{SCfigure}
    \centering
    \includegraphics[height=.85\paperheight]{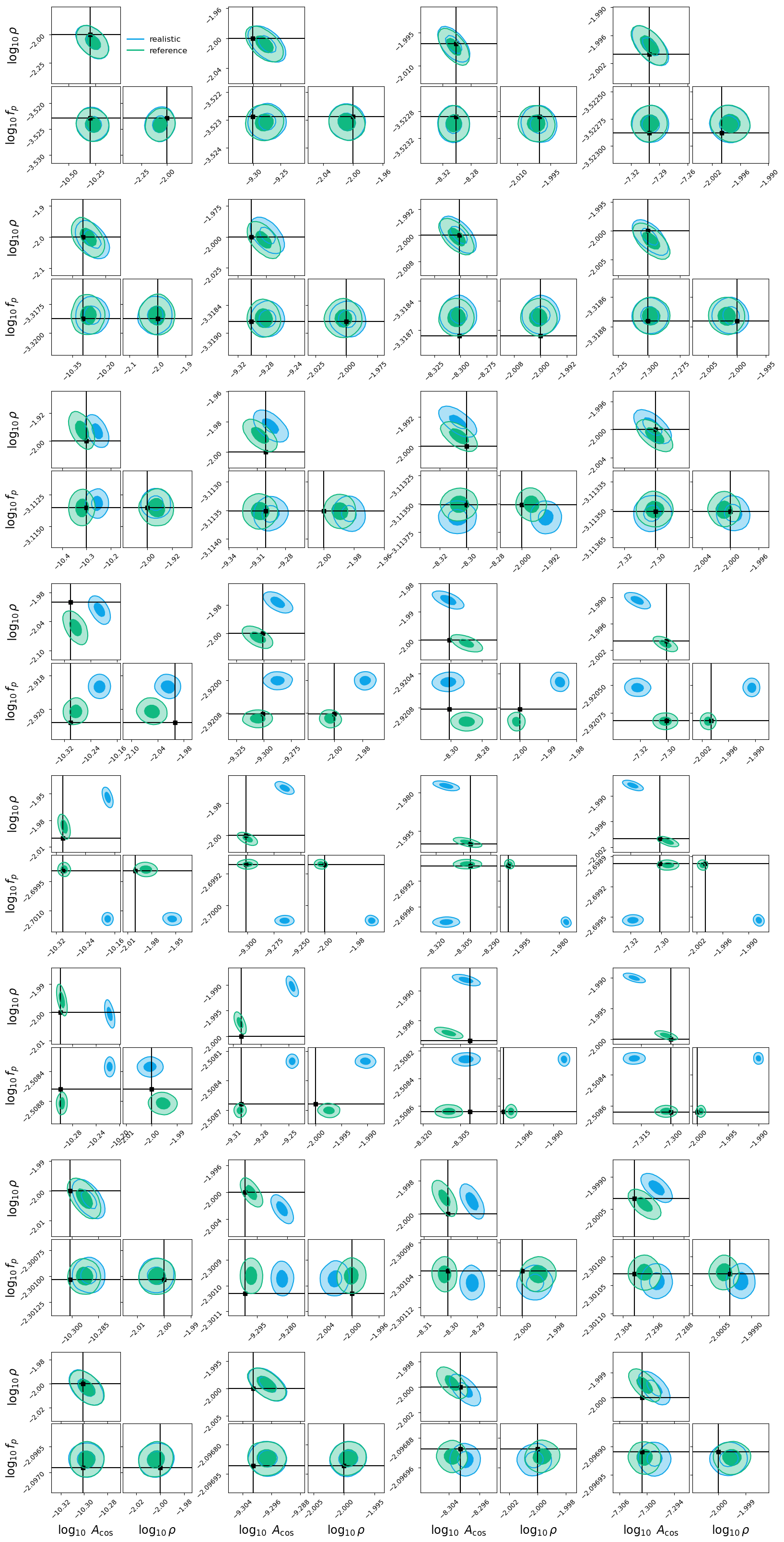}
    \caption{Posterior distributions of the cosmological parameters for all narrow injections with $\rho=10^{-2}$. Each corner plot corresponds to the upper-right panel of \cref{fig:noise_posterior}, for different values of the peak frequency ($f_p$) and amplitude ($\Abg$) of the injected signal. Plots are arranged top-to-bottom by increasing peak frequency and left-to-right by increasing peak amplitude.
    Realistic posteriors are shown in light blue, while the reference case is shown in emerald.
    Notice the increase in the bias between the two cases around the knee frequency of the astrophysical stochastic signal, $f\sim3$~mHz.}
    \label{fig:all_posteriors}
\end{SCfigure}

\begin{figure}[!tbp]
    \centering
    \includegraphics[width=\linewidth]{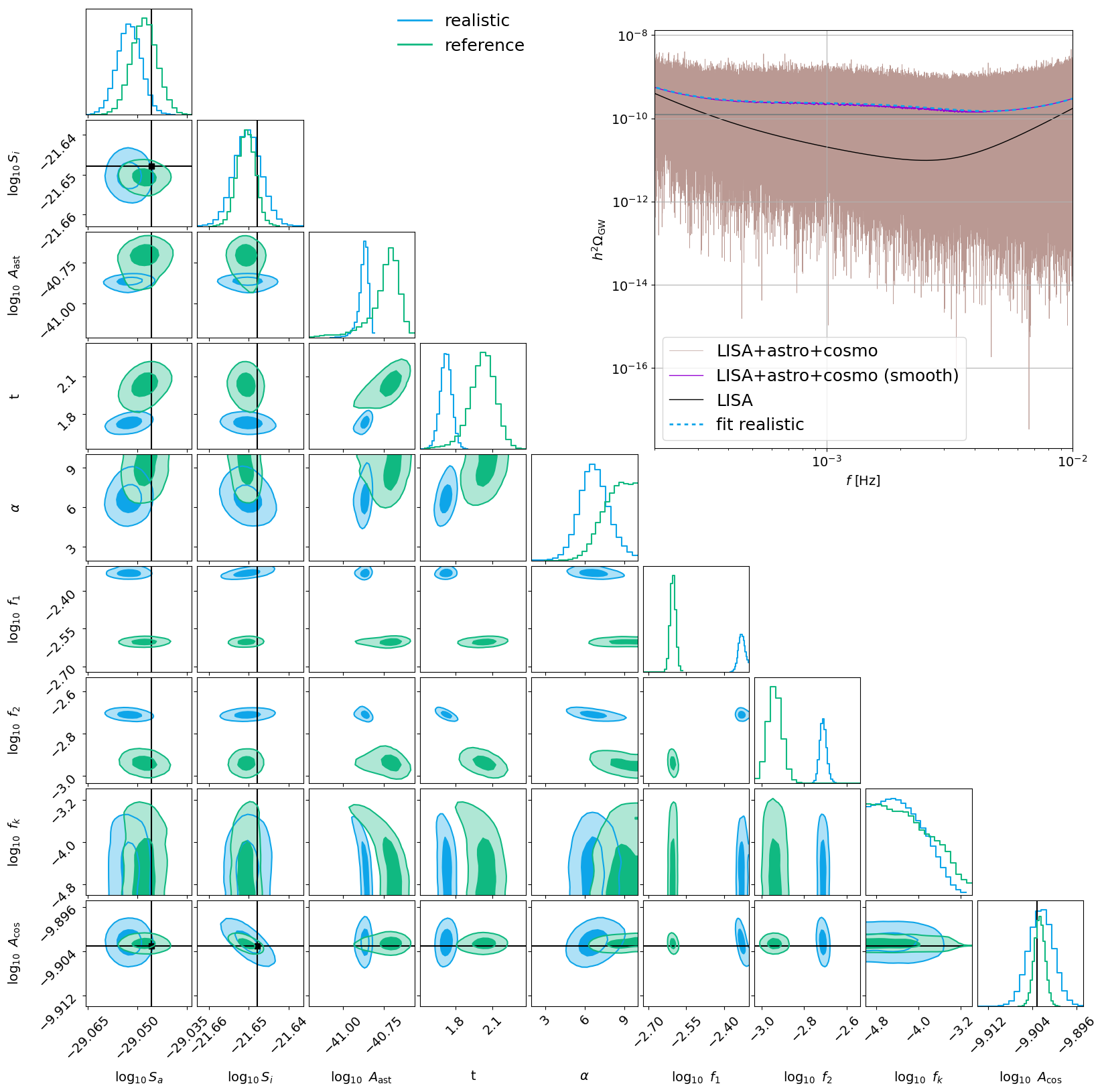}
    \caption{Full posteriors, including cosmological, astrophysical, and LISA parameters, for a \emph{flat} injection at $\Abg=1.25\cdot10^{-10}$.}
    \label{fig:posterior_full_flat}
\end{figure}

\Cref{fig:all_posteriors} summarizes the posterior distributions for all \emph{narrow} injections, with width $\rho=10^{-2}$, focusing on the cosmological parameters only.
\Cref{fig:posterior_full_flat} illustrates the full posterior for a representative flat injection at $\Abg=1.25\cdot10^{-10}$, discussed in \cref{subsec:flat_injection}.
The code to reproduce the results and the plots of the full set of posteriors are available at \cite{git_LISA_ForeBackground}.


\clearpage
\newgeometry{top=2cm, bottom=2cm, left=1cm, right=.7cm}
\sidecaptionvpos{figure}{c}
\clearpage
\restoregeometry

\newpage
\bibliographystyle{apsrev4-2}
\bibliography{bib}

\end{document}